\documentclass[aps,prl,twocolumn,superscriptaddress,nofootinbib,floatfix,amsmath,amssymb]{revtex4-2}
\usepackage{microtype}
\usepackage{graphicx,needspace,slashed}
\usepackage[hidelinks]{hyperref}
\usepackage{xcolor}
\usepackage[normalem]{ulem}
\DeclareSymbolFont{bbgreek}{U}{bbold}{m}{n}
\DeclareMathSymbol{\bbGamma}{\mathord}{bbgreek}{0}

\newcommand{\as}{a_s}
\newcommand{\bx}{\bar{x}}

\newcommand{\ct}[1]{\mathrm{#1}}

\newcommand{\KM}{\mathrm{KM}}
\newcommand{\dd}{\mathrm{d}}
\newcommand{\lp}{\mathrm{LP}}
\newcommand{\ep}{\epsilon}

\newcommand{\piontitle}{Next-to-Next-to-Next-to-Leading-Order QCD Prediction  \\
for the Photon-Pion  Transition Form Factor}
\hypersetup{pdftitle={\piontitle},
  pdfauthor={Long-Bin Chen, Yao Ji, Bo-Xuan Shi, Yu-Ming Wang}}
\AddToHook{env/thebibliography/begin}{\interlinepenalty=10000\relax}
\makeatletter
\renewcommand{\section}{\@startsection{section}{1}{\z@}{17pt plus 2pt minus 2pt}{10pt}{\normalfont\small\bfseries\centering}}
\makeatother

\begin{document}
\title{\piontitle}
\author{Long-Bin Chen}
\email{chenlb@gzhu.edu.cn}
\affiliation{School of Physics and Materials Science, Guangzhou University,
  Guangzhou 510006, China}

\author{Yao Ji}
\email{yaoji@cuhk.edu.cn}
\affiliation{School of Science and Engineering, The Chinese University of
  Hong Kong, Shenzhen, Guangdong 518172, China}
\affiliation{South China Center for Particle and Nuclear Physics, Southern Center for Nuclear-Science Theory (SCNT), Institute of Modern Physics, Chinese Academy of Sciences, Huizhou 516000, China}

\author{Bo-Xuan Shi}
\email{shibx@pku.edu.cn}
\affiliation{Center for High Energy Physics, Peking University,
  5 Yiheyuan Road, Beijing 100871, China}

\author{Yu-Ming Wang}
\email{wangyuming@nankai.edu.cn}
\affiliation{School of Physics, Nankai University, Weijin Road 94,
  Tianjin 300071, China
\vspace{0.20 cm}}

\date{\today}

\begin{abstract}

We calculate  for the first time the  complete  three-loop  QCD  correction to the leading-twist contribution of
the photon-pion transition form factor with  the hard-collinear factorization formalism,
by employing  three distinct but equivalent  technical frameworks for the  self-consistent treatment
of $\gamma_5$ in dimensional regularization.
Remarkably,  the newly  derived   three-loop  hard function  entering  the perturbative  factorization formula
of the exclusive  $\gamma \gamma^{\ast} \to \pi$  form factor  turns out to be fully expressible  in terms of harmonic polylogarithms,
with the indices  $\{0, \, 1\}$, rather than the  more general  transcendental functions  of Goncharov polylogarithms
that already   appear  in  the  matching  coefficient for the doubly virtual photon-pion form factor at next-to-next-to-leading order.
Incorporating further the  next-to-next-to-leading-logarithmic resummation for the established QCD factorization formula
with the standard renormalization-group formalism,  we then carry out the state-of-the-art analysis for the flagship  photon-pion form factor  from first field-theoretical principles, which are evidently beneficial for disentangling  numerous phenomenological  models
of the leading-twist pion light-cone  distribution amplitude  thanks to the ever-growing precision of the Belle II  experiment.

\end{abstract}

\maketitle
\flushbottom
\setlength{\baselineskip}{\dimexpr\baselineskip+.25pt\relax}
\addtolength{\abovedisplayskip}{-1pt}
\addtolength{\belowdisplayskip}{-1pt}

\clubpenalty=5000
\widowpenalty=5000
\brokenpenalty=3000

\section{Introduction}

It is generally accepted that the flagship photon-pion transition form factor is among the simplest and most significant
measurable  quantities for unraveling the factorization structure of  scattering amplitudes of hard exclusive reactions
at an unprecedented level  and for exploring the  intricate   partonic landscape of the composite hadron system
in a theoretically clean fashion.
Advancing  our understanding towards such an elementary hadron form factor has therefore become the central focus of
the worldwide hadron-physics programs over the past  decades.
As a matter of fact,  the pioneering  theoretical  investigations of this gold-plated  form factor
(see, for instance, \cite{Cornwall:1966zz,Gross:1971zzn,Brodsky:1971ud})
predate the very formulation of  Quantum Chromodynamics (QCD) as the fundamental theory of strong interactions,
motivated by its intimate connection with the celebrated axial anomaly.
Unsurprisingly,  the field-theoretic   description of  the   two-photon  transition  form factor
\cite{Lepage:1979zb,Lepage:1980fj,Braaten:1982yp,Wang:2017ijn}  has continuously  become the  invaluable  touchstone for
establishing the hard-collinear factorization formalism  for the entire  spectrum  of benchmark  hadronic processes
with large momentum transfers.
In particular,  the underlying  collinear strong interaction  dynamics of the exclusive  $\gamma \gamma^{\ast} \to \pi$  form factor
turns out to be encapsulated in the leading-twist pion light-cone distribution amplitude (LCDA) at leading power
in the large momentum expansion,  which further constitutes   an  indispensable ingredient for
obtaining   the  truly  quantitative predictions of a large variety of exclusive heavy-flavour hadron decay observables
within the QCD-based technical  frameworks \cite{Beneke:1999br,Lu:2022kos,Beneke:2001at,Ali:2007ff,Wang:2008rk,Huang:2024xii,Huang:2026mrf,
Li:2010nn,Li:2012nk,Li:2012md,Lu:2009cm,Belyaev:1994zk,Khodjamirian:2011ub,Khodjamirian:2020mlb}.
It remains interesting to  point out that the (double-virtual) photon-to-pion form factors are also of paramount importance
for evaluating the hadronic light-by-light (HLbL) scattering contribution to the anomalous magnetic moment of the muon
in an  appealing  dispersive approach \cite{Colangelo:2014dfa,Colangelo:2015ama,Colangelo:2017fiz,Aoyama:2020ynm}
(see   \cite{Jegerlehner:2017gek} for an additional and comprehensive account of this subject).

Experimentally,   the space-like photon-pion form factor in the low momentum transfer range
$0.5 \, {\rm GeV^2}  \leq  Q^2 \leq   2.7 \, {\rm GeV^2}$  has  been first  measured
from  the two-photon fusion reaction $e^{+} \, e^{-} \to e^{+} \, e^{-} \, \pi^{0}$
with the ``single-tagged"   strategy  by the ${\tt CELLO}$  Collaboration \cite{CELLO:1990klc},
whose results have been  recently  confronted   with an independent  measurement in the appreciably  broader  kinematic interval
$Q^2 \in   [0.2,  \,  3.5 ] \, {\rm GeV^2}$ by exploiting the $2.93 \, {\rm fb}^{-1}$ data set
collected with the  ${\tt BESIII}$  detector  \cite{BESIII:2025zjx}.
The landmark  measurements of the photon-pion form factor covering   the intermediate  momentum transfer region
$Q^2 \in   [1.5,  \,  9.0 ] \, {\rm GeV^2}$  have  been   carried out  by drawing upon
the $(2.88 \pm 0.03) \, {\rm fb}^{-1}$ data sample collected with  the ${\tt CLEO II}$  detector  \cite{CLEO:1997fho}.
Intriguingly,  the higher-precision ${\tt BaBar}$ measurements  based upon the data sample corresponding to
an integrated luminosity of approximately $442 \, {\rm fb}^{-1}$  \cite{BaBar:2009rrj} could  on the one hand comfortably accommodate
the earlier  ${\tt CLEO}$ experimental data points in the kinematic regime $Q^2 \in   [4.0,  \,  9.0 ] \, {\rm GeV^2}$,
but on the other hand, reveal an unexpected scaling behaviour of the $\gamma \gamma^{\ast} \to \pi$  form factor
in the  large  momentum transfer  range $Q^2 \in   [10.0,  \,  40.0] \, {\rm GeV^2}$,
thus triggering  a storm of enthusiasm in the QCD theory community  with diverse perspectives
(see, for instance, \cite{Radyushkin:2009zg,Polyakov:2009je,Agaev:2010aq,Pham:2011zi,Mikhailov:2009kf,Bakulev:2011rp,Brodsky:2011xx,
Kroll:2010bf,Li:2013xna,Li:2014xda}  for further  discussions).
By contrast,  the subsequent  independent exploration of the  $759 \, {\rm fb}^{-1}$ data sample  accumulated with
the ${\tt Belle}$ detector \cite{Belle:2012wwz} did not corroborate the previously observed ``anomalous"  scaling  pattern
for the photon-pion form factor at high  momentum transfers, yielding instead the measured results  broadly consistent with
theoretical expectations.
The  emerged  outstanding  tension   between the current  ${\tt BaBar}$ and ${\tt Belle}$  measurements of
the  photon–pion transition form factor thus lends  heightened  urgency to conducting
the  fresh  and  updated   measurements  from the  ${\tt Belle \,\, II}$ experiment \cite{Belle-II:2018jsg},
with the considerable improvement  on   the  integrated luminosity as well as  on  the trigger efficiency,
and in the meanwhile to substantially   elevating  the predictive power for this  high-profile and  cleanest
hadronic  observable   with  the  rigorous  field-theoretical  methodologies.

An elegant and model-independent  description of the leading-power contribution of the photon-pion form factor
in the large-momentum expansion has   been systematically developed   with the hard-collinear factorization formalism \cite{Lepage:1979zb,Lepage:1980fj,Efremov:1979qk} (see \cite{Khodjamirian:1997tk,Wang:2017ijn,Jakob:1994hd,Kroll:1996jx,Musatov:1997pu,
Stefanis:2000vd,Nandi:2007qx,Li:2013xna,Li:2014xda} for  alternative   QCD  techniques).
In particular,  the textbook next-to-leading-order (NLO) computation of this benchmark hadron form factor had already been
accomplished  with the diagrammatic factorization method  more than four decades ago \cite{delAguila:1981nk,Braaten:1982yp,Kadantseva:1985kb} (see,  however,  \cite{Wang:2017ijn} for an attractive formulation with the  modern effective field theory).
Quite encouragingly,  the complete next-to-next-to-leading-order (NNLO) determination  of the short-distance matching coefficient
in the factorized expression for  the exclusive  $\gamma \gamma^{\ast} \to \pi$  form factor  has  now  been fulfilled
in an analytic fashion  by  taking advantage of the hard-collinear factorization formalism in the presence of
evanescent operators \cite{Gao:2021iqq}, and independently,  by employing an ingenious  bootstrap  technique
on the basis of the critical conformal invariance prescription \cite{Braun:2021grd}.
The  extraordinary  milestones towards the significantly  more  formidable  next-to-next-to-next-to-leading-order (${\rm N^3LO}$)
prediction of the photon-to-pion form factor can be  aptly exemplified   by the meticulous  construction of the three-loop
renormalization kernel for the leading-twist pion distribution amplitude in the ${\rm \overline{MS}}$ scheme \cite{Chen:2026kvj}
and by the triumphant extraction of the three-loop hard function for the vector  flavour-nonsinglet contribution to
deeply virtual Compton scattering (DVCS) \cite{Chen:2026aot}.
It is our primary objective in this Letter  to  truly  bring to fruition  such an  ambitious programme of evaluating
the  three-loop  QCD  contribution  of   the $\gamma \gamma^{\ast} \to \pi$  form factor,
by means of three  mutually  independent theoretical frameworks:
I)  the modern effective field paradigm with the inclusion of evanescent operators \cite{Dugan:1990df,Herrlich:1994kh,Buras:1989xd}
(see \cite{Beneke:2005vv,Beneke:2006mk,Huang:2024ugd,Ji:2024iak,Huang:2025bbk} for  massive  applications
in higher-order perturbative computations),
II) the innovative bootstrap strategy  grounded in conformal invariance at the critical point \cite{Braun:2013tva,Braun:2014vba,Braun:2016qlg,Braun:2018mxm},
III) the established  Kr\"{a}nkl--Manashov renormalization  prescription \cite{Krankl:2011gch}
especially  suitable for the covariant trace  formalism,  thereby laying the requisite  technical foundation
for QCD predictions of hitherto unattained precision  encompassing an exceedingly broad spectrum  of hard exclusive processes.
Phenomenological significance of the thus determined three-loop  radiative  correction to the space-like photon-pion form factor
will subsequently be scrutinized  with recourse to  four  representative  models for the leading-twist pion distribution amplitude.

\section{Hard-Collinear Factorization Framework}

The photon-pion transition form factor (TFF) for the
exclusive process $\gamma^*(q)\gamma(p')\to\pi^0(p)$
with $q^2=-Q^2<0$ and $p'^2=0$
is defined by
\begin{align}
 &\int\!\dd^4z\,e^{-iq\cdot z}
 \langle\pi^0(p)|{\rm T}\{j_\mu(z),  \,  j_\nu(0)\}|0\rangle\notag\\*
 &  = i  \, \varepsilon_{\mu\nu\alpha\beta} \, p^\alpha  \, q^\beta
 F_{\gamma\pi}(Q^2)\,,
 \label{eq:tff-definition}
\end{align}
where $j_\mu=\sum_f Q_f \, \bar q_f \, \gamma_\mu \, q_f$ denotes  the electromagnetic current.
We adopt the convention $\varepsilon_{0123}=-1$ for the four-dimensional Levi-Civita tensor.
In the isospin symmetry limit, the leading-power
contribution to the photon-pion TFF at large momentum
transfer can be written in the factorized form~\cite{Lepage:1979zb,Lepage:1980fj}
\begingroup
\medmuskip=2mu
\thickmuskip=3mu
\small
\thinmuskip=2.5mu
\begin{equation}
 F_{\gamma\pi}^{\lp}(Q^2)
 =\frac{(Q_u^2-Q_d^2)f_\pi}{\sqrt{2}\,Q^2}
 \int_0^1\!\dd x\,\mathbb{T}(x,Q^2,\nu,\mu)\,\phi_\pi(x,\mu)\,,
 \label{eq:fact}
\end{equation}
\endgroup
where the perturbatively calculable hard coefficient function (CF)
$\mathbb{T}=\sum_{\ell=0}^{\infty}\as^\ell\,\mathbb{T}^{(\ell)}$,
with $a_s=\alpha_s/(4\pi)$, depends on both the renormalization
scale $\nu$ and the factorization scale $\mu$. The leading-twist
pion LCDA $\phi_\pi$ entering the factorization formula~\eqref{eq:fact}
is defined by the renormalized matrix element~\cite{Balitsky:1987bk,Gao:2021iqq}
\begin{align}
 &\langle\pi^0(p)|\bigl[\bar q(z\bar n)[z\bar n,0]\,
 \slashed{\bar n}\gamma_5 q(0)\bigr]_R|0\rangle\notag\\*
 & =- if_\pi\,\bar n\!\cdot\!p
 \int_0^1\!\dd x\,e^{ixz\bar n\cdot p}\phi_\pi(x,\mu)\,.
 \label{eq:da-definition}
\end{align}
Here $f_\pi$ is the pion decay constant and the
flavor-nonsinglet combination $(\bar u u-\bar d d)/\sqrt{2}$ is
understood. Introducing two light-like vectors $n$ and $\bar n$ with
$n\cdot\bar n=2$ allows for the decomposition
$p^\mu=(\bar n\cdot p)n^\mu/2$ at leading power.
The light-like Wilson line
$[z\bar n,0]$ ensures gauge invariance.
The twist-two pion LCDA  is normalized to unity, $\int_0^1 \dd x\,\phi_\pi(x,\mu)=1$,
and is symmetric under the exchange  $x\leftrightarrow\bx$, with $\bx\equiv 1-x$,  by virtue of charge-conjugation invariance.
Its conformal partial-wave expansion accordingly takes the form
\begin{equation}
 \phi_\pi(x,\mu)=6\,x\bx\sum_{n=0,2,\ldots}
     a_n(\mu)\,C_n^{3/2}(2x-1)\,.
 \label{eq:da}
\end{equation}
Unless otherwise stated, both $\mathbb{T}$ and $\phi_\pi$ are defined
in the $\overline{\rm MS}$ scheme with an anticommuting $\gamma_5$
in naive dimensional regularization (NDR).

Since the hard CF is independent of the external states employed
in the matching calculation, we can replace the pion in
Eq.~\eqref{eq:tff-definition} by an on-shell quark-antiquark pair
and consider the following four-point QCD correlation function
\begin{equation}
\Pi_{\mu\nu}=\int\!\dd^D z\,e^{-iq\cdot z} \,
\langle q(xp)\bar q(\bx p)|{\rm T}\{j_\mu(z), \, j_\nu(0)\}|0\rangle\,,
\label{eq:partonic-correlator}
\end{equation}
where the quark and antiquark carry the collinear momenta $xp$ and
$\bx p$, respectively. The Lorentz decomposition in
Eq.~\eqref{eq:tff-definition} implies that only the antisymmetric part
of $\Pi_{\mu\nu}$ contributes to the pion TFF. We evaluate the
corresponding QCD amplitude in dimensional regularization with
$D=4-2\ep$. The ultraviolet (UV) divergences are removed by
renormalizing the strong coupling constant in the $\overline{\rm MS}$
scheme, while the remaining infrared (IR) singularities cancel upon
matching onto the renormalized light-ray operators.

\section{Three-Loop QCD Computation}
\label{sec:direct}

\begin{figure}[!ht]
 \centering
 \includegraphics[width=\linewidth]{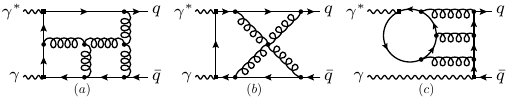}
 \caption{Sample three-loop Feynman diagrams contributing to the
 four-point QCD correlation function~\eqref{eq:partonic-correlator}.}
 \label{fig:topologies}
\end{figure}

We now turn to the three-loop computation of the four-point QCD
correlation function defined in Eq.~\eqref{eq:partonic-correlator}.
Employing \textsc{QGRAF}~\cite{Nogueira:1991ex} and
\textsc{FeynArts}~\cite{Hahn:2000kx}, we generate the 2184 contributing
Feynman diagrams, three representative examples of which are
displayed in Fig.~\ref{fig:topologies}.
Of particular interest is the photon-singlet contribution illustrated
in Fig.~\ref{fig:topologies}(c), which is proportional to $\sum_f Q_f$
and first arises at this order owing to color conservation and the Furry theorem.

We perform the Dirac and tensor reductions with in-house routines.
The collinearity of the two outgoing momenta
implies nontrivial linear relations among the propagator denominators.
Upon partial fractioning, we further reduce the resulting scalar
integrals to 407 master integrals by applying the integration-by-parts
(IBP) identities~\cite{Tkachov:1981wb,Chetyrkin:1981qh,Laporta:2000dsw}
with the program \textsc{FIRE}~\cite{Smirnov:2008iw,Smirnov:2019qkx}.
Factoring out the overall dependence on $Q^2$ enables us to construct
a canonical system of differential equations in $x$ with the alphabet
$\{x,1-x\}$~\cite{Kotikov:1990kg,Remiddi:1997ny,Gehrmann:1999as,Henn:2013pwa,Jian:2026ugp}.
We reconstruct the boundary conditions analytically from
high-precision \textsc{AMFlow} results~\cite{Liu:2017jxz,Liu:2020kpc,Liu:2021wks,Liu:2022mfb,Liu:2022chg,Huang:2026rjb}
by means of the PSLQ algorithm~\cite{Ferguson:1992pslq,Ferguson:1999pslq}.
The master integrals can thus be expressed in terms of harmonic
polylogarithms (HPLs)~\cite{Remiddi:1999ew} with indices $\{0,1\}$
to the required orders in~$\ep$.

\section{Ultraviolet Renormalization and Infrared Subtractions}

We are now in a position to determine the hard CF entering
Eq.~\eqref{eq:fact} by matching the QCD amplitude obtained above
onto the twist-two light-ray operators. Employing the equations
of motion for the external quarks, we find that the antisymmetric
part of the correlation function~\eqref{eq:partonic-correlator}
involves a single Dirac structure
$\tfrac12\slashed{\bar n}[\gamma_\perp^\mu,\gamma_\perp^\nu]$,
which reduces to $i\varepsilon_\perp^{\mu\nu}\slashed{\bar n}\gamma_5$
in four dimensions, with $\varepsilon_\perp^{\mu\nu}=
\varepsilon^{\mu\nu\alpha\beta}\bar n_\alpha n_\beta/2$.
We are thus led to introduce the physical and evanescent
twist-two light-ray operators in $D$ dimensions~\cite{Wang:2017ijn,Gao:2021iqq,Shi:2026ccu}
\begin{align}
 {\cal O}_{\rm P}^{\mu\nu}
 &=i\varepsilon_\perp^{\mu\nu}\bar q(z\bar n)[z\bar n,0]\,
 \slashed{\bar n}\gamma_5 q(0)\,,\notag\\*
 {\cal O}_{\rm E}^{\mu\nu}
 &=\bar q(z\bar n)[z\bar n,0]\,
 \frac{\slashed{\bar n}}{2}
 [\gamma_\perp^\mu,\gamma_\perp^\nu]q(0)
 -{\cal O}_{\rm P}^{\mu\nu}\,.
 \label{eq:dirac-basis}
\end{align}
Upon renormalization of the strong coupling constant, we write
the antisymmetric part of the flavor-nonsinglet QCD correlation
function in Eq.~\eqref{eq:partonic-correlator} as
\begin{equation}
 \Pi^{[\mu\nu]}=\frac{i(Q_u^2-Q_d^2)}{2\sqrt{2}\,\bar n\cdot p}\,
 A\otimes\sum_{a={\rm P,E}}\langle{\cal O}_a^{\mu\nu}\rangle^{(0)}\,,
 \label{eq:qcd-amplitude}
\end{equation}
where $A\equiv A(x,Q^2,\nu,\ep)$ denotes the scalar QCD amplitude
and $\otimes$ denotes the convolution in the longitudinal momentum
fraction. The corresponding matching relation in momentum space reads
\begingroup
\medmuskip=3mu
\begin{equation}
 A\otimes\sum_{a={\rm P,E}}\langle{\cal O}_a^{\mu\nu}\rangle^{(0)}
 =\mathbb{T}\otimes\langle{\cal O}_{{\rm P},R}^{\mu\nu}\rangle
 +T_{\rm E}\otimes\langle{\cal O}_{{\rm E},R}^{\mu\nu}\rangle\,.
 \label{eq:bare-matching}
\end{equation}
\endgroup

For on-shell external quarks, the higher-order QCD corrections to the bare operator matrix elements reduce to scaleless integrals
and hence vanish in dimensional regularization.
The renormalized matrix  elements can thus be expressed as
$\langle{\cal O}_{a,R}^{\mu\nu}\rangle = \sum_{b={\rm P,E}}Z_{ab}\otimes  \langle{\cal O}_{b}^{\mu\nu}\rangle^{(0)}$.
The renormalization constant $Z_{\rm PP}$ is fully determined  by the three-loop
Efremov--Radyushkin--Brodsky--Lepage (ERBL) evolution kernel
of the pion LCDA in the $\overline{\rm MS}$/NDR  scheme~\cite{Chen:2026kvj}.
For the mixing of ${\cal O}_{\rm E}^{\mu\nu}$ into
${\cal O}_{\rm P}^{\mu\nu}$, we determine $Z_{\rm EP}$ by
requiring that the renormalized matrix elements of the evanescent
operator vanish between physical states in four
dimensions~\cite{Dugan:1990df,Herrlich:1994kh,Buras:1989xd}.

Expanding both sides of Eq.~\eqref{eq:bare-matching} in powers of
$\as$ and comparing the coefficients of
$\langle{\cal O}_{\rm P}^{\mu\nu}\rangle^{(0)}$, we arrive at the
master formula for the three-loop hard CF
\begingroup
\medmuskip=3mu
\begin{equation}
 \mathbb{T}^{(3)}=A^{(3)}-\sum_{k=0}^{2}\,\Bigl[
 \mathbb{T}^{(k)}\otimes Z_{\rm PP}^{(3-k)}
 +T_{\rm E}^{(k)}\otimes Z_{\rm EP}^{(3-k)}
 \Bigr]\,.
 \label{eq:ndr-matching}
\end{equation}
\endgroup
The subtraction of the collinear singularities in
Eq.~\eqref{eq:ndr-matching} necessitates the computation of the
one- and two-loop QCD amplitudes through $\mathcal O(\ep^2)$
and $\mathcal O(\ep)$, respectively.

\begin{figure}[!t]
 \centering
 \includegraphics[width=\linewidth]{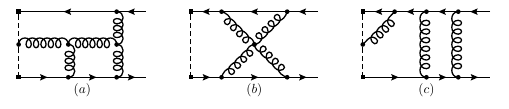}
 \caption{Representative three-loop Feynman diagrams contributing
 to the mixing of ${\cal O}_{\rm E}^{\mu\nu}$ into
 ${\cal O}_{\rm P}^{\mu\nu}$. The dashed line denotes the Wilson line.}
 \label{fig:evanescent-topologies}
\end{figure}

We determine the three-loop mixing of the evanescent operator
${\cal O}_{\rm E}^{\mu\nu}$ into ${\cal O}_{\rm P}^{\mu\nu}$ by
evaluating the quark matrix elements of the twist-two
light-ray operators in Eq.~\eqref{eq:dirac-basis}.
Following the conformal approach to the renormalization-group (RG)   evolution of the pion
LCDA~\cite{Chen:2026kvj,Braun:2013tva,Braun:2014vba,Braun:2016qlg,Braun:2018mxm,Braun:2017cih},
we reconstruct the nonforward evolution kernel with its full
Dirac structure in $D$ dimensions from the conformal Ward
identities~\cite{Mueller:1993hg,Belitsky:1999gu}, by applying
the three-loop forward anomalous dimensions and the special
conformal anomaly computed through two loops. Projecting onto
the operator basis in Eq.~\eqref{eq:dirac-basis} and imposing
the renormalization condition on ${\cal O}_{\rm E}^{\mu\nu}$, we
obtain the analytic expression for $Z_{\rm EP}^{(3)}(y,x)$.
As an independent check, we evaluate
$\mathbb{T}^{(0)}\otimes Z_{\rm EP}^{(3)}$ directly from the
three-loop diagrams exemplified in Fig.~\ref{fig:evanescent-topologies}
by employing off-shell external quarks as the IR
regulator~\cite{Wang:2017ijn,Gao:2021iqq,Shi:2026ccu}
and performing the Born convolution prior to the loop
integrations. Both calculations yield identical analytic
results throughout $0 \leq x \leq 1$.

Upon combining the individual contributions in
Eq.~\eqref{eq:ndr-matching}, we obtain the infrared-finite
three-loop hard CF
\begingroup
\medmuskip=2mu
\thickmuskip=3mu
\begin{align}
 \mathbb{T}^{(3)}(x,L)&=\frac{1}{x\bx}\bigg\{\bigg[
   C_F^3\,\mathbb{K}_{\ct{3F}}
  +C_F^2 C_A\,\mathbb{K}_{\ct{2FA}}
  +C_F C_A^2\,\mathbb{K}_{\ct{F2A}}\notag\\
 &{}+C_F^2\beta_0\,\mathbb{K}_{\ct{2F}\beta_0}
  +C_F\beta_1\,\mathbb{K}_{\ct{F}\beta_1}
  +C_F\beta_0^2\,\mathbb{K}_{\ct{F2}\beta_0}\notag\\
 &\textcolor{blue}{{}+\frac{\sum_f Q_f}{Q_u+Q_d}\,
    \frac{d_{abc}d^{abc}}{N_c}\,\mathbb{K}_{\gamma\ct{S}}}\bigg]
  +[x\leftrightarrow\bx]\bigg\}\,,
 \label{eq:supp-full-hard}
\end{align}
\endgroup
where we have introduced the shorthand notation $L=\ln(\mu^2/Q^2)$  and the standard colour factors  $C_F=(N_c^2-1)/(2N_c)$
and   $C_A=N_c$,  with the first two  coefficients of the QCD $\beta$-function taking the familiar forms
$\beta_0=(11C_A-2n_f)/3$ and  $\beta_1=[34C_A^2-(10C_A+6C_F)n_f]/3$  for  $n_f$ active quark flavors.
The photon-singlet contribution $\mathbb{K}_{\gamma\ct{S}}$  is independent of $L$ since the corresponding charge structure
first appears at three loops.
The analytic expressions for $\mathbb{K}_i$ are
collected in the \hyperref[sec:supp-hard]{Supplemental Material}.
Employing the three-loop evolution equation of the leading-twist pion LCDA~\cite{Chen:2026kvj},
we have explicitly verified the  RG invariance of the hard-collinear factorization formula~\eqref{eq:fact}
through $\mathcal O(\as^3)$.

\section{Independent Field-Theoretic Verifications}
\label{sec:checks}

We now present two independent verifications of the three-loop
hard CF in Eq.~\eqref{eq:supp-full-hard} and further examine its
asymptotic behavior in the endpoint region.
We first verify that the renormalization-scheme dependence of
the hard CF cancels against that of the pion LCDA in
Eq.~\eqref{eq:fact}. To this end, we perform the matching
calculation in the Kr\"{a}nkl--Manashov (KM) scheme~\cite{Krankl:2011gch}, in which
the twist-two quark light-ray operator is renormalized with open
spinor indices. Applying the conformal technique described below
Eq.~\eqref{eq:ndr-matching}, we determine the corresponding
three-loop renormalization constant $\mathbb{Z}_{\KM}(y,x)$,
which enables us to subtract the collinear singularities of the
QCD amplitude and extract the hard CF $\mathbb{T}_{\KM}^{(3)}$.
We further determine the finite conversion kernel
$K_\pi=Z_{\rm PP}\otimes Z_{\KM}^{-1}$, where $Z_{\KM}$ denotes
the projection of $\mathbb{Z}_{\KM}$ onto
$\slashed{\bar n}\gamma_5$ in $D$ dimensions. We have verified
the following analytical identity through three loops
\begin{equation}
 \mathbb{T}\otimes\phi_\pi^{\rm NDR}=\mathbb{T}\otimes \left ( K_\pi\otimes\phi_\pi^{\KM} \right )=\mathbb{T}_{\KM}\otimes\phi_\pi^{\KM}\,.
 \label{eq:ep-kernel}
\end{equation}

\begin{figure*}[!t]
\begin{minipage}[t]{\columnwidth}
 \centering
 \includegraphics[width=\linewidth]{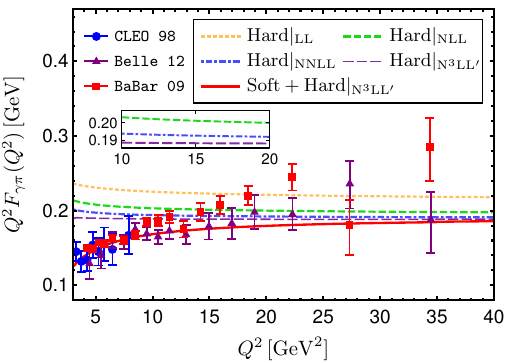}
 \caption{Leading-power predictions for $Q^2 F_{\gamma\pi}$ from
 LL to ${\rm N^3LL^{\prime}}$ for Model~I at $\nu^2=Q^2$ and $\mu^2=Q^2/2$.
 The solid red curve adds the soft correction from the
 light-cone sum rule through twist
 six~\cite{Agaev:2010aq} to the ${\rm N^3LL^{\prime}}$ result, with the
 leading-twist overlap subtracted. The data are taken  from
 \texttt{CLEO~98}~\cite{CLEO:1997fho}, \texttt{Belle~12}~\cite{Belle:2012wwz}
 and \texttt{BaBar~09}~\cite{BaBar:2009rrj}.}
 \label{fig:orders}
\end{minipage}\hfill
\begin{minipage}[t]{\columnwidth}
 \centering
 \includegraphics[width=\linewidth]{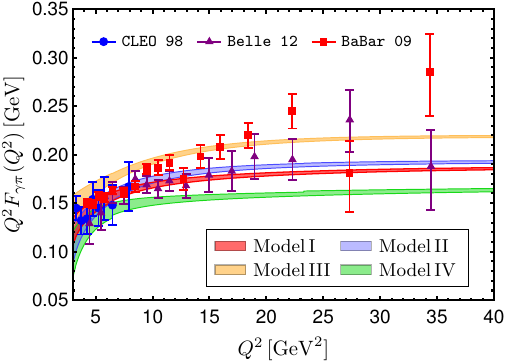}
 \caption{${\rm N^3LL^{\prime}}$ predictions for Models~I--IV including the
 soft contribution evaluated as in Fig.~\ref{fig:orders} for each pion DA.
 At fixed LCDA inputs and soft contributions, the bands give
 the full range of predictions obtained by varying the renormalization
 and factorization scales independently over $\nu^2\in[Q^2/2, \, 2Q^2]$
 and $\mu^2\in[Q^2/4, \, 3Q^2/4]$, respectively.}
 \label{fig:models}
\end{minipage}
\end{figure*}

Following the formalism in~\cite{Braun:2020yib,Braun:2021tzi,Braun:2021grd}, we further exploit conformal symmetry
at the Wilson–Fisher fixed point of QCD to perform a nontrivial independent check of the three-loop hard CF.
We take the known nonsinglet DIS CFs~\cite{Blumlein:2022gpp,Davies:2016ruz} and the ``auxiliary vector CF'' as input
and impose the constraints of conformal symmetry.
Here the $\epsilon$-finite ``auxiliary vector CF'' is constructed from the three-loop DVCS amplitudes
by reversing the relative sign between the $s$- and $u$-channel contributions~\cite{Chen:2026aot}.
It is fully independent of the QCD amplitude $A$ in Eq.~\eqref{eq:qcd-amplitude}, and the two coincide only at tree level.
The resulting ${\mathbb T}^{(3)}$ agrees exactly with that obtained in the evanescent operator approach in Eq.~\eqref{eq:ndr-matching}.

Finally, the exchanged quark  carrying a large virtuality  becomes collinear to the on-shell photon   in the threshold region.
Applying the threshold factorization theorem ~\cite{Schoenleber:2022myb,Schoenleber:2024dvq}  then allows us to
determine the leading $1 / x$ behaviour of the perturbative kernel  $\mathbb{T}$  in terms of the hard matching coefficient for
the space-like quark form factor~\cite{Baikov:2009bg,Lee:2010cga,Gehrmann:2010ue} and the photonic radiative jet function~\cite{Lunghi:2002ju,Bosch:2003fc,Liu:2020ydl,Huang:2026fck,Ji:2026jwu,Liu:2026ajj}.
We have explicitly verified that this factorization relation reproduces the complete leading-power threshold expansion of $\mathbb{T}^{(3)}(x,L)$,  ranging from the maximally enhanced contribution $C_F^3 \ln^6 x/(6x)$
all the way down to the non-logarithmic $1/x$ term.

\section{Numerical Analysis}

We will devote  this section  to exploring phenomenological significance of the newly determined
three-loop  hard-scattering contribution  to the photon-pion form factor at leading-power  accuracy.
It thus proves instructive to  draw upon four representative models of  the leading-twist pion distribution amplitude
at the  reference scale $\mu_0 = 1.0 \, {\rm GeV}$.
Our first sample model $\phi_{\pi}^{\rm Model \,  I}(x, \mu_0)
= \left [ \Gamma(2 + 2   \alpha_{\pi}) / \Gamma^2 (1 + \alpha_{\pi}) \right ] \, (x \, \bar x)^{\alpha_{\pi}}$
is originally motivated by  the celebrated correspondence between the string  theory in  anti-de Sitter space and conformal field theories
in   physical space-time \cite{Brodsky:2007hb} and is subsequently refined  by  enforcing  an updated   lattice  constraint
on  the lowest Gegenbauer moment $a_2(\mu_0)=0.161^{+0.026}_{-0.027}$ \cite{RQCD:2019osh},  thereby yielding an improved extraction of
the non-perturbative  parameter $\alpha_{\pi}(\mu_0)=0.460^{+0.074}_{-0.065}$  adopted  in this Letter.
The numerical intervals for the three lowest conformal moments   in  our  model II:
$\{a_2, \, a_4, \, a_6 \}\, (\mu_0) =  \{0.221(89), \,  0.091(44), \, 0.049(30)  \}$ \cite{LatticeParton:2026hce},
are taken  from the state-of-the-art lattice simulation of an appropriate quasi-distribution function
in the framework of large momentum effective theory \cite{Ji:2013dva,Ji:2014gla}.
By contrast,  the   parameter set  in our model III:   $\{a_2, \, a_4, \, a_6, \, a_8 \}\, (\mu_0)
=  \{0.269(47), \,  0.185(62), \, 0.141(96), \, 0.049(116)  \}$ \cite{Cheng:2020vwr}  has  been   obtained by
confronting  the light-cone QCD sum rules for  the space-like pion electromagnetic form factor \cite{Braun:1999uj}
with  the modulus representation  of this fundamental hadronic observable.
We further  take advantage of an alternative   parameter set for the first two non-trivial conformal coefficients (hereafter Model IV)
$\{a_2, \, a_4 \}\, (\mu_0) =  \{0.203^{+0.069}_{-0.057}, \,  -0.143^{+0.094}_{-0.087}  \}$ \cite{Bakulev:2001pa,Mikhailov:2016klg,Stefanis:2020rnd} extracted from the non-perturbative technique of QCD sum rules
with non-local quark and gluon condensates \cite{Mikhailov:1988nz,Mikhailov:1991pt,Bakulev:1991ps}.
In particular, we will employ  the five-loop running of the strong coupling  in the ${\rm \overline{MS}}$ scheme
\cite{Baikov:2016tgj,Herzog:2017ohr,Luthe:2017ttg}   with the four-loop matching across  the heavy-quark thresholds
\cite{Schroder:2005hy,Chetyrkin:2005ia},  adopting the world-average value of $\alpha_s^{(5)}(m_Z)$  \cite{ParticleDataGroup:2026mpi}
as the initial condition.
Moreover,  the renormalization scale for the strong coupling $\alpha_s$ will be varied in the interval
$\nu^2 \in  [Q^2 /2,    \,  2 \, Q^2]$ around the default value $Q^2$.
Instead,   we set the factorization scale characterizing the hard-scale  fluctuation of off-shell partonic fields
as $\mu^2 = \langle x \rangle \, Q^2$ with an  empirically favoured range $1/4 \leq  \langle x \rangle \leq 3/4$ \cite{Agaev:2010aq},
which corresponds to the average  virtuality of the exchanged light-flavour quark  at tree-level  order
(see  \cite{Melic:2001wb,Melic:1998qr,Stefanis:1997zyh,Mojaza:2012mf,He:2006ud,Wang:2015ndk,DiGiustino:2023jiq}
for an elaborate   discussion  on  this aspect of scale setting).

In order to facilitate an in-depth exploration of the  distinct strong interaction  dynamics
dictating the photon-pion form factor in the experimentally accessible kinematic  regime,
we present explicitly in Figure \ref{fig:orders} the obtained theory predictions for the leading-power hard-scattering contribution to
this high-profile  measurable  quantity in  the  leading-logarithmic (LL),  NLL,  NNLL  and ${\rm N^3LL^{\prime}}$ approximations,
where the primed notation  signifies an  omission of the  yet unknown four-loop RG evolution of the twist-two  pion
distribution amplitude, and for the further inclusion of the soft non-factorizable correction
estimated within the dispersive framework  up to  twist-six accuracy \cite{Agaev:2010aq,Agaev:2012tm},
by taking   our  model  I of $\phi_{\pi}(x, \mu_0)$ for the purpose of illustration.
It then  becomes  apparent from this comparative  investigation   that the newly determined three-loop factorizable QCD correction
to the photon-pion form factor   can reduce the  previously established    NNLL  prediction by an amount of  $(2-4) \, \%$
for    $Q^2 \in   [5.0,  \,  30.0 ] \, {\rm GeV^2}$,  whereas  the genuine two-loop radiative  correction  accounts for
an approximate  $(4-7) \, \%$  numerical suppression of the NLL contribution  in  the same  kinematic domain
as  observed  earlier  in  \cite{Gao:2021iqq}.
Interestingly, taking into account the power-suppressed  long-distance  contribution to the exclusive $\gamma \gamma^{\ast} \to \pi$
form factor remains  particularly  instrumental in  accommodating  the available  experimental data
at  moderate momentum transfers.
It remains important to point out  here that  discarding the higher Gegenbauer moments dynamically generated  by
the three-loop RG  evolution of the leading-twist pion distribution amplitude \cite{Braun:2017cih}
can  indeed   exert an appreciable influence on   the predicted  magnitude of the complete three-loop perturbative correction
to  the photon-pion form factor  for   $Q^2 \geq 20 \, {\rm GeV^2}$.

We further  proceed to  display in Figure \ref{fig:models} our eventual theory predictions for the photon-pion form factor
with the four sample models for the leading-twist pion distribution amplitude discussed above,
juxtaposed   with  the three  experimental measurements from  \texttt{CLEO~98}~\cite{CLEO:1997fho},
\texttt{BaBar~09}~\cite{BaBar:2009rrj}   and  \texttt{Belle~12}~\cite{Belle:2012wwz}
in the kinematic domain   $3.0  \, {\rm GeV^2}  \leq  Q^2 \leq   40.0 \, {\rm GeV^2}$.
It can be readily observed that the yielding numerical  predictions with both  the anti-de Sitter-QCD inspired  model
and the shape-parameter set extracted  from the  latest  lattice simulation   strike a delicate balance
between  the \texttt{BaBar~09} and \texttt{Belle~12} data  in the large  momentum transfer regime.
In particular,  the  striking  discrepancy  between the yellow and green  uncertainty bands
can be traced in large measure to the opposite signs of   the very  conformal moment $a_4(\mu_0)$
for the twist-two pion distribution amplitude in our  models III and  IV,
which can in turn engender qualitatively distinct patterns of   interference with
the leading non-asymptotic  contribution  from the lowest non-trivial Gegenbauer coefficient.
The extraordinary snapshot of the well-separated uncertainty bands for  all   four representative models under  consideration
due to the variations of both  the renormalization and factorization  scales in the prescribed  intervals  opens up
the tantalizing prospect  of  unravelling  the intricate behaviours of the  twist-two pion distribution amplitude,
in tandem with   the envisaged   high-precision measurement at the ongoing  ${\tt Belle \,\, II}$ experiment.

\section{Conclusions}

In conclusion, we have endeavored to carry out for the first time the rigorous three-loop QCD computation
of the high-profile  photon-pion transition form factor within the hard-collinear factorization framework,
by taking advantage of the three completely independent factorization prescriptions  to perform
the delicate UV renormalization and  IR  subtractions for the appropriate  partonic matrix element systematically.
Taking into account further  the recently derived  three-loop  evolution of the leading-twist pion distribution amplitude
in the ${\rm \overline{MS}}$ scheme \cite{Chen:2026kvj} then permitted us to demonstrate explicitly the anticipated RG invariance
of the established perturbative factorization  formula  for the exclusive photon-pion form factor at leading-power accuracy.
Importantly,  the very inclusion of  our newly obtained   three-loop radiative correction to the short-distance  coefficient function
can bring about an enormous impact on the predicted photon-pion form factor over a wide range of momentum transfers,
by adopting the four sample phenomenological models of the twist-two  pion distribution amplitude.

As a natural by-product, we have analytically determined  the three-loop RG evolution kernel for the leading-twist
pion distribution amplitude in the KM  prescription as well as  the perturbative conversion  kernel
for this fundamental parton  density function  between the ${\rm \overline{MS}}$ scheme and  the KM scheme.
Moreover,  the three-loop hard coefficient function  derived here for the photon–pion  form factor
admits an immediate  analytic continuation to DVCS kinematics, thereby furnishing its counterpart
in the axial-vector  flavour-nonsinglet channel.
In  particular,  the currently  developed methodologies to extract perturbative  matching  coefficients
can be apparently  extended to the multi-loop computations for a large variety of benchmark hard exclusive reactions
(such as  the doubly virtual photon-pion form factor, the pion electromagnetic form factor,
and the more topical  heavy-flavour hadron  decay form factors),
which will be highly beneficial, on the one hand, for uncovering deeper layers of the elaborate analytic structures
of perturbative quantum field  theories, and on the other hand, for enabling very precise theory predictions
for the cornerstone quark-flavour observables to match  the ever-increasing accuracy of numerous experimental measurements.

\begin{acknowledgments}
\section*{Acknowledgements}

L.B.C. acknowledges support from the National Natural Science Foundation of China under Grant No.  12622504,
and from the Guangdong Basic and  Applied Basic Research Foundation under grant No. 2025B1515020009.
Y.J. is grateful for the support from the National Natural Science Foundation of China under Grant Nos. 12535006 and 12647103,
from  the Guangdong Basic and Applied Basic Research Foundation under grant No. 2026A1515011306,
and from the University Development Fund of the Chinese University of Hong Kong, Shenzhen, under the grant No. UDF01003869.
B.X.S. acknowledges support from the National Natural Science Foundation of China under Grant Nos. 12325503 and 12647170.
The research of Y.M.W. is  supported in part by the  National Natural Science Foundation of China
under  Grants No. 12475097 and No. 12535006,  by the Natural Science Foundation of Tianjin under  Grant No. 25JCZDJC01190,
and by the Fundamental Research Funds for the Central Universities under   Grant No. 63261180.

We utilized  GPT (\texttt{sol6.1}) merely to facilitate an extraction of  the evanescent-to-physical operator mixing  effect,
which enters  the master formula  for  the  short-distance coefficient function  within the effective field theory framework.
On the contrary,  the challenging three-loop QCD computation of the bare four-point partonic  matrix element  was
completely carried out by the authors  themselves.

\end{acknowledgments}

\vspace{0.3 cm}

\section{Note Added}

While this paper was being finalized the work \cite{Feng:2026uiu} appeared,
in which the   Kr\"{a}nkl--Manashov renormalization  prescription \cite{Krankl:2011gch}  for the bare QCD matrix element
was implemented  to  derive   the  three-loop  hard function for the factorized  photon-pion form factor
first in this particular scheme, and then converted it to the desired  expression in the ${\rm \overline{MS}}$ scheme
by virtue  of the matching relation for the leading-twist pion LCDA  between these two renormalization schemes.
By contrast, we have successfully determined in this Letter  the three-loop  coefficient function entering
the hard-collinear factorization formula for  the photon-pion form factor
by applying the three entirely independent theoretical  frameworks:
I) the modern effective field theory formalism with the inclusion of evanescent operators,
II) the efficient  bootstrap  method exploiting conformal symmetry at the critical point,
III) the consistent  Kr\"{a}nkl--Manashov renormalization strategy  within the covariant trace technique.
Remarkably, we have demonstrated in an analytical fashion that all three field-theoretic  methodologies
can indeed  bring about the identical predictions for the physical photon-pion form factor,
thus enabling us to rigorously validate  the renormalization-scheme dependent  matching coefficient at three-loop order.

In particular, we have manifestly accounted for  the distinctive  photon-singlet contribution of the three-loop hard function
in this Letter, due to  photon emission from a closed  fermion loop  (see Figure \ref{fig:topologies}(c) for one sample diagram),
which exhibits a characteristic dependence on the sum of the electric charges of all active quark flavors.
Notably,  the authors of  \cite{Feng:2026uiu} {\it did not} take into account this novel and finite three-loop radiative correction
to the short-distance matching coefficient, by  performing  their diagrammatic calculation in the three-flavour QCD framework
such that $Q_u + Q_d + Q_s = 0$.
It is evident that  such an  oversimplified technical setup  is,  on the one hand, in contradiction with
the conceptual foundations that justify  the perturbative matching for the considered four-point partonic matrix element and,
on the other hand, difficult to reconcile with  the remarkably  broad range  of momentum transfers
$Q^2 \in  [1.0, \, 36.0] \, {\rm GeV^2}$ explored  in their  numerical analysis.

Importantly, we have further incorporated  the numerically prominent soft non-factorizable contribution
to the exclusive photon-pion form factor from the long-distance photon emission  at twist-six accuracy
by invoking the dispersion relation  technique \cite{Agaev:2010aq,Agaev:2012tm}
(see \cite{Nandi:2007qx,Li:2013xna,Li:2014xda}  for further discussions within the transverse-momentum-dependent factorization framework),
whose numerical significance was  however not investigated  at any detail  in \cite{Feng:2026uiu}
with   phenomenologically acceptable  models for both  the two-particle  and three-particle  pion distribution amplitudes.
As a matter of fact,  taking into account  the thus estimated  soft  correction to the $\gamma^{\ast} \gamma \to \pi$ form factor
within the dispersive framework  can still  result in an  enormous  modification of the leading-power hard-scattering contribution
with one representative  model for the collinear  pion distribution amplitudes at one-loop order
even for the space-like photon virtuality as high as $Q^2= 30 \, {\rm GeV^2}$ \cite{Agaev:2010aq}.
Needless to say,  the  factorizable hard-scattering   contribution of the  photon-pion form factor
with the state-of-the-art lattice extraction  for the leading-twist  pion LCDA alone,
even at three-loop accuracy, falls short of  describing  the available  experimental  data
in both the moderate and intermediate $Q^2$ regions,
without the further inclusion of  the  (competing)  non-factorizable effect from the  ``end-point" Feynman mechanism.

\section{Data Availability}

The full analytic results for the hard matching coefficient  $\mathbb{T}$, the two renormalization constants
$Z_{\rm EP}$ and  $\mathbb{Z}_{\KM}$, as well as  the conversion kernel $K_\pi$  at  three-loop order
are explicitly  provided in the ancillary  Mathematica files \texttt{HardKernel.wl}, \texttt{ZEP.wl},
\texttt{ZKM.wl} and  ~\texttt{KMtoNDR.wl}, respectively,
which are further  attached to the arXiv preprint version of this Letter.

\appendix
\onecolumngrid

\section*{SUPPLEMENTAL MATERIAL}

\subsection*{Analytic results for the three-loop hard coefficient}
\label{sec:supp-hard}

We decompose $\mathbb{K}_i$ entering Eq.~\eqref{eq:supp-full-hard}
into scale-independent and logarithmic terms
\begin{equation}
 \mathbb{K}_i(x,L)=\mathbb{R}_i(x)+\sum_{j=1}^{3}L^j\,\bbGamma_{i,j}(x)\,,
 \qquad i=\ct{3F},\,\ct{2FA},\,\ct{F2A},\,\ct{2F}\beta_0,\,\ct{F}\beta_1,\,\ct{F2}\beta_0,\,\gamma\ct{S}\,.
 \label{eq:supp-colors}
\end{equation}
Here $d_{abc}d^{abc}=(N_c^2-1)(N_c^2-4)/(16N_c)$.
The photon-singlet contribution vanishes for three active quark
flavors owing to $Q_u+Q_d+Q_s=0$.

In the following, we suppress the argument $x$ of the HPLs~\cite{Remiddi:1999ew}
and employ the standard shorthand notation
$H_{m,\ldots}=H_{\underbrace{\scriptstyle 0,\ldots,0}_{m-1},\,1,\ldots}$
for positive integers $m$. The scale-independent terms read
\begingroup
\setlength{\jot}{1.75pt}
\allowdisplaybreaks[4]
\begin{align}
\mathbb{R}_{\ct{3F}}(x)={}& - \frac{7255}{48} - 137 \zeta_3^{2} - \frac{26041 \zeta_6}{72}
   - \zeta_2 \left(\frac{1804 x \bx \zeta_3}{3} - \frac{1043 \zeta_3}{3} + \frac{5551}{12}
   - \frac{68 \zeta_3}{3 x \bx} + \frac{10 \zeta_3}{3 x^{2} \bx^{2}}\right)
   - \zeta_3 \left(\frac{82}{3} - \frac{10}{3 x \bx}\right) \notag \\*
&{} - \zeta_4 \left(\frac{2828 x \bx}{3} - \frac{2159}{24} + \frac{691}{6 x \bx}
   - \frac{20}{x^{2} \bx^{2}}\right) + \zeta_5 \left(\frac{1400 x \bx}{3} - \frac{3713}{6}
   + \frac{240}{x \bx} - \frac{100}{3 x^{2} \bx^{2}}\right) \notag \\
&{} - \left[\frac{46265 x}{24} - \zeta_2 \left(292 x^{2} + 52 x \zeta_3 - \frac{496 x}{3}
   + 68 \zeta_3 - \frac{169}{3} + \frac{20}{3 \bx}\right)\right. \notag \\*
&\quad\left.{}+ \zeta_3 \left(\frac{1123 x}{3} - \frac{424}{3} - \frac{212}{3 \bx}
   + \frac{20}{\bx^{2}} + \frac{40}{x}\right) + \zeta_4 \left(384 x^{2} + \frac{17 x}{3}
   + \frac{5}{3} - \frac{14}{3 \bx}\right) - \zeta_5 \left(652 x + 28\right)\right]\,\ln x \notag \\
&{} + \left[\frac{7531 x}{24} - \zeta_2 \left(\frac{404 x^{2}}{3} - \frac{95 x}{3}
   - \frac{104}{3} + \frac{12}{\bx} - \frac{10}{3 \bx^{2}}\right)\right. \notag \\*
&\quad\left.{}+ \zeta_3 \left(28 x^{2} + 81 x - 81\right)
   - \zeta_4 \left(\frac{249 x}{2} + \frac{11}{2}\right) + \frac{1073}{24}
   - \frac{10}{3 \bx}\right]\,\ln^{2} x \notag \\
&{} + \frac{1}{3}\left(\vphantom{\frac{1}{x}}1580 x^{2} \zeta_3 - 961 x \zeta_2
   - 1864 x \zeta_3 - 805 x \zeta_4 + 1840 x + 478 \zeta_2 + 1666 \zeta_3\right. \notag \\*
&\quad\left.{}+ 377 \zeta_4 + 2 + \frac{20 \zeta_2}{\bx} - \frac{504 \zeta_3}{\bx}
   + \frac{100 \zeta_3}{\bx^{2}} + \frac{20 \zeta_2}{x} - \frac{24 \zeta_3}{x}\right)\,H_{2} \notag \\
&{} - \left[\frac{143 x}{9} + \frac{\zeta_2}{3}\left(24 x \bx + 6 x - \frac{56}{3}
   + \frac{2}{3 \bx}\right) + \frac{\zeta_3}{3}\left(8 x - 28\right)\right]\,\ln^{3} x \notag \\
&{} - \left[292 x^{2} + \frac{308 x}{3} - \zeta_2 \left(\frac{256 x^{2}}{3} + 84 x
   - 86 - \frac{104}{3 \bx} + \frac{20}{3 \bx^{2}}\right) + \zeta_3 \left(\frac{80 x}{3}
   - \frac{928}{3}\right) + 27 - \frac{20}{3 \bx}\right]\,H_{3} \notag \\
&{} - \frac{1}{3}\left(320 x^{2} \zeta_2 - 876 x^{2} + 100 x \zeta_2 + 96 x \zeta_3
   + 435 x + 4 \zeta_2 - 248 \zeta_3 + 140 + \frac{4 \zeta_2}{\bx}
   - \frac{20}{\bx}\right)\,H_{2,0} \notag \\
&{} - \left[2 \zeta_2 \left(26 x^{2} + \frac{161}{3}\right) - \frac{296 \zeta_3}{3}
   + \frac{1}{3}\left(76 x \zeta_2 - 600 x \zeta_3 - 718 x - 37
   - \frac{20}{x}\right)\right]\,H_{2,1} \notag \\
&{} + \left(x \zeta_2 - \frac{11 x}{36} - \frac{9}{2}\right)\,\ln^{4} x
   + \left[\frac{808 x^{2}}{3} - \frac{x}{3}\left(580 \zeta_2 + 401\right) + 180 \zeta_2
   + 147\right]\,H_{4} \notag \\
&{} + \left[\frac{382 x}{3} - 2 \zeta_2 \left(\frac{148}{3} - 56 x\right) - \frac{298}{3}
   - \frac{24}{\bx} + \frac{20}{3 \bx^{2}}\right]\,H_{3,0} \notag \\
&{} - \frac{2}{3}\left(404 x^{2} - 146 x \zeta_2 - 135 x + 202 \zeta_2 - 70
   + \frac{2}{\bx}\right)\,H_{3,1} \notag \\
&{} - \left[\frac{808 x^{2}}{3} - 4 x \left(\frac{68 \zeta_2}{3} + 3\right) + 64 \zeta_2
   + \frac{202}{3} - \frac{24}{\bx} + \frac{20}{3 \bx^{2}}\right]\,H_{2,0,0} \notag \\
&{} + \frac{2}{3}\left(22 x \zeta_2 + 392 x + 110 \zeta_2 - 113 - \frac{10}{\bx}\right)\,H_{2,2} \notag \\
&{} + \left[\frac{808 x^{2}}{3} - \frac{x}{3}\left(136 \zeta_2 + 1171\right)
   - \frac{64 \zeta_2}{3} + 54 + \frac{4}{3 \bx} + \frac{20}{3 x}\right]\,H_{2,1,0} \notag \\
&{} - \left[4 x \left(7 \zeta_2 - \frac{116}{3}\right) - 28 \zeta_2 - \frac{46}{3}\right]\,H_{2,1,1}
   + \frac{3 x}{10}\,\ln^{5} x + \left(\frac{62 x}{3} - 64\right)\,H_{5}
   - \left(4 x^{2} + \frac{154 x}{3} + 20\right)\,H_{4,0} \notag \\
&{} + \left(480 x^{2} - 232 x - \frac{74}{3}\right)\,H_{4,1}
   - \left(44 x^{2} - \frac{148 x}{3} - \frac{196}{3} + \frac{4}{3 \bx}\right)\,H_{3,0,0} \notag \\
&{} - \left(144 x^{2} + \frac{82 x}{3} - \frac{70}{3} - \frac{100}{3 \bx}
   + \frac{20}{3 \bx^{2}}\right)\,H_{3,2} - \left(\frac{784 x^{2}}{3} - \frac{632 x}{3}
   - 22 + \frac{4}{3 \bx}\right)\,H_{3,1,0} \notag \\
&{} - \left(48 x^{2} + 90 x - 18\right)\,H_{3,1,1} + \left(48 x^{2} + 8 x + \frac{80}{3}
   + \frac{4}{3 \bx}\right)\,H_{2,0,0,0} \notag \\
&{} + \frac{2}{3}\left(248 x^{2} - 247 x + 125 - \frac{50}{\bx} + \frac{10}{\bx^{2}}\right)\,H_{2,3}
   + \left(144 x^{2} - \frac{586 x}{3} + \frac{124}{3}\right)\,H_{2,2,0} \notag \\
&{} + \left(140 x^{2} - \frac{32 x}{3} - \frac{344}{3} + \frac{4}{3 x}\right)\,H_{2,2,1}
   - \left(384 x^{2} - 350 x + \frac{298}{3} - \frac{4}{3 \bx}\right)\,H_{2,1,0,0} \notag \\
&{} + \left(4 x^{2} + \frac{26 x}{3} + \frac{202}{3} - \frac{4}{3 x}\right)\,H_{2,1,2}
   - \left(96 x^{2} - 2 x - \frac{40}{3}\right)\,H_{2,1,1,0} + \frac{20}{3}\left(5 x
   + 2\right)\,H_{2,1,1,1} \notag \\
&{} + \frac{\bx}{6}\left(\ln^{6} x + 224\,H_{2,0,0,0,0}\right) + \left(164 x - 192\right)\,H_{6}
   - \frac{16}{3}\left(19 x - 13\right)\,H_{5,0} - \left(\frac{1840 x}{3} - 656\right)\,H_{5,1} \notag \\
&{} + \left(24 x + 16\right)\,H_{4,0,0} + \left(\frac{904 x}{3} - \frac{824}{3}\right)\,H_{4,2}
   + \left(\frac{580 x}{3} - \frac{724}{3}\right)\,H_{4,1,0} + \left(\frac{1040 x}{3}
   - 336\right)\,H_{4,1,1} \notag \\
&{} - \left(16 x - 24\right)\,H_{3,0,0,0} - \frac{8}{3}\left(17 x - 16\right)\,H_{3,3}
   + \left(48 x - \frac{40}{3}\right)\,H_{3,2,0} - \frac{8}{3}\left(133 x - 127\right)\,H_{3,2,1} \notag \\
&{} + \left(108 x - \frac{524}{3}\right)\,H_{3,1,0,0} - \left(40 x - \frac{304}{3}\right)\,H_{3,1,2}
   + \left(204 x - \frac{652}{3}\right)\,H_{3,1,1,0} - \left(\frac{92 x}{3}
   - 48\right)\,H_{3,1,1,1} \notag \\
&{} - \frac{8}{3}\left(23 x - 13\right)\,H_{2,4} + \left(24 x + \frac{8}{3}\right)\,H_{2,3,0}
   - \left(92 x - 160\right)\,H_{2,3,1} - \frac{32}{3}\left(7 - 10 x\right)\,H_{2,2,0,0} \notag \\
&{} + \left(\frac{76 x}{3} - \frac{256}{3}\right)\,H_{2,2,2} - \frac{4}{3}\left(1
   - 25 x\right)\,H_{2,2,1,0} + \left(160 x - 136\right)\,H_{2,2,1,1}
   - \left(4 x + 20\right)\,H_{2,1,0,0,0} \notag \\
&{} - \frac{4}{3}\left(49 x - 68\right)\,H_{2,1,3} - \frac{4}{3}\left(29 x - 77\right)\,H_{2,1,2,0}
   - \frac{112}{3}\left(2 - x\right)\,H_{2,1,2,1} + \left(\frac{484 x}{3}
   - 220\right)\,H_{2,1,1,0,0} \notag \\*
&{} - \frac{8}{3}\left(4 - x\right)\,H_{2,1,1,2} - \left(124 x - \frac{412}{3}\right)\,H_{2,1,1,1,0}
   - 24 x\,H_{2,1,1,1,1},
 \label{eq:supp-hard-3F}\\[5pt]
\mathbb{R}_{\ct{2FA}}(x)={}& \frac{162707}{720} + \frac{40057 \zeta_2}{90} +
   \frac{\zeta_3}{90}\left(30781 + \frac{1908}{x \bx}\right) + \zeta_4\left(\frac{11659 x \bx}{15}
   - \frac{104827}{180} + \frac{2731}{10 x \bx} - \frac{354}{5 x^{2} \bx^{2}}\right) \notag \\*
&{} + \frac{\zeta_2 \zeta_3}{15}\left(8638 x \bx - 5366 - \frac{497}{x \bx} + \frac{78}{x^{2}
   \bx^{2}}\right) - \zeta_5\left(\frac{2620 x \bx}{3} - \frac{15857}{30} + \frac{1034}{3 x \bx} -
   \frac{52}{x^{2} \bx^{2}}\right) + \frac{475 \zeta_3^{2}}{3} + \frac{2893 \zeta_6}{36} \notag \\
&{} + \left[\frac{1091761 x}{540} + \frac{60587}{540} - \frac{\zeta_2}{135}\left(50112 x^{2} -
   26513 x - 7810 + \frac{3186}{\bx}\right)\right. \notag \\*
&\quad \left.{}- \zeta_3\left(\frac{792 x^{2}}{5} - \frac{8155 x}{9} + \frac{16682}{45} +
   \frac{374}{3 \bx} - \frac{354}{5 \bx^{2}} - \frac{312}{5 x}\right) +
   \frac{\zeta_4}{30}\left(7776 x^{2} + 2415 x - 958 - \frac{140}{\bx}\right)\right. \notag \\*
&\quad \left.{}- \zeta_2 \zeta_3\left(72 x + 44\right) + \zeta_5\left(40 - 580
   x\right)\right]\,\ln x \notag \\
&{} - \left[\frac{20797 x}{45} + \frac{374}{9} - \frac{59}{5 \bx} - \frac{\zeta_2}{30}\left(4802
   x^{2} - 2617 x - 396 + \frac{630}{\bx} - \frac{354}{\bx^{2}}\right) +
   \frac{\zeta_3}{15}\left(978 x^{2} + 1081 x - 1470\right)\right. \notag \\*
&\quad \left.{}- \frac{\zeta_4}{2}\left(185 x + 1\right)\right]\,\ln^{2} x \notag \\
&{} - \left[\frac{8471 x}{15} + \frac{20671}{135} - \frac{\zeta_2}{45}\left(8672 x - 8593 -
   \frac{468}{\bx} - \frac{468}{x}\right)\right. \notag \\*
&\quad \left.{}+ \frac{2 \zeta_3}{15}\left(3655 x^{2} - 3797 x + 3946 - \frac{1765}{\bx} +
   \frac{390}{\bx^{2}} - \frac{60}{x}\right) - \frac{\zeta_4}{3}\left(334 x +
   69\right)\right]\,H_{2} \notag \\
&{} - \left[\frac{248}{45} - \frac{3967 x}{90} + \frac{\zeta_2}{45}\left(180 x^{2} + 13 x - 122 -
   \frac{10}{\bx}\right) + \zeta_3\left(\frac{68 x}{3} - 14\right)\right]\,\ln^{3} x \notag \\
&{} + \left[\frac{1856 x^{2}}{5} - \frac{3229 x}{135} + \frac{70}{9} - \frac{52}{5 \bx} - \frac{2
   \zeta_2}{15}\left(920 x^{2} + 231 x - 322 - \frac{361}{\bx} + \frac{78}{\bx^{2}}\right) +
   \frac{4 \zeta_3}{3}\left(79 x - 253\right)\right]\,H_{3} \notag \\
&{} - \left[\frac{1856 x^{2}}{5} - \frac{21104 x}{135} + \frac{106}{27} + \frac{118}{5 \bx} -
   \zeta_2\left(\frac{496 x^{2}}{3} - 18 x - \frac{208}{5} + \frac{4}{3 \bx}\right) +
   \zeta_3\left(44 x + \frac{208}{3}\right)\right]\,H_{2,0} \notag \\
&{} - \left[\frac{58142 x}{135} + \frac{1663}{45} + \frac{118}{5 x} + \frac{2
   \zeta_2}{15}\left(141 x^{2} - 182 x + 167\right) + \frac{4 \zeta_3}{3}\left(214 x +
   25\right)\right]\,H_{2,1} \notag \\
&{} + \frac{1}{6}\left(9 x \zeta_2 - 5 x - 12 \zeta_2 + 8\right)\,\ln^{4} x - \left[\frac{5594
   x^{2}}{15} - \frac{866 x}{5} + 64 + \frac{8 \zeta_2}{3}\left(79 - 76 x\right)\right]\,H_{4} \notag \\
&{} + \left[\frac{264 x^{2}}{5} - \frac{6547 x}{45} - \frac{188}{45} + \frac{42}{\bx} -
   \frac{118}{5 \bx^{2}} + \zeta_2\left(\frac{184}{3} - 52 x\right)\right]\,H_{3,0} \notag \\
&{} + \left[\frac{4802 x^{2}}{15} - \frac{1549 x}{9} - \frac{964}{15} + \frac{4}{3 \bx} +
   \zeta_2\left(4 x + \frac{68}{3}\right)\right]\,H_{3,1} \notag \\
&{} + \left[\frac{4802 x^{2}}{15} + \frac{67 x}{9} + \frac{3898}{45} - \frac{42}{\bx} +
   \frac{118}{5 \bx^{2}} + \frac{8 \zeta_2}{3}\left(13 - 17 x\right)\right]\,H_{2,0,0} \notag \\
&{} - \left[176 x^{2} + \frac{616 x \bx}{5} + \frac{1123 x}{45} - \frac{2591}{15} - \frac{52}{5
   \bx} + \frac{4 \zeta_2}{3}\left(43 - 11 x\right)\right]\,H_{2,2} \notag \\
&{} - \left[\frac{802 x^{2}}{3} - \frac{12754 x}{45} + \frac{4951}{45} + \frac{4}{3 \bx} +
   \frac{52}{5 x} - \frac{32 \zeta_2}{3}\left(5 x + 1\right)\right]\,H_{2,1,0} +
   \frac{4}{3}\left(30 x \zeta_2 - 105 x - 28 \zeta_2 + 2\right)\,H_{2,1,1} \notag \\
&{} + \frac{4}{15}\left(259 x - 188\right)\,H_{5} - \frac{2}{15}\left(321 x^{2} - 490 x -
   227\right)\,H_{4,0} - \frac{2}{15}\left(3240 x^{2} - 2095 x - 259\right)\,H_{4,1} \notag \\
&{} + \frac{2}{15}\left(501 x^{2} - 780 x + 126 + \frac{10}{\bx}\right)\,H_{3,0,0} +
   \frac{2}{15}\left(1260 x^{2} - 310 x - 163 - \frac{351}{\bx} +
   \frac{78}{\bx^{2}}\right)\,H_{3,2} \notag \\
&{} - \frac{2}{15}\left(1940 x \bx + 113 x - 261 - \frac{10}{\bx}\right)\,H_{3,1,0} +
   \frac{2}{15}\left(180 x^{2} + 103 x - 122\right)\,H_{3,1,1} \notag \\
&{} - \frac{4}{45}\left(270 x^{2} - 560 x - 1034 \bx + 1085 + \frac{15}{\bx}\right)\,H_{2,0,0,0} -
   \frac{2}{15}\left(1580 x^{2} - 738 x + 362 - \frac{351}{\bx} +
   \frac{78}{\bx^{2}}\right)\,H_{2,3} \notag \\
&{} - \frac{4}{15}\left(630 x^{2} - 942 x + 581\right)\,H_{2,2,0} - \frac{2}{15}\left(861 x^{2} +
   76 x - 1115 + \frac{10}{x}\right)\,H_{2,2,1} \notag \\
&{} - \frac{4}{3}\left(288 x \bx - 47 x - 118 + \frac{1}{\bx}\right)\,H_{2,1,0,0} +
   \frac{2}{15}\left(321 x^{2} - 331 x + 82 + \frac{10}{x}\right)\,H_{2,1,2} \notag \\
&{} + \left(48 x^{2} + \frac{224 x}{5} - 134\right)\,H_{2,1,1,0} + \left(96 - 88 x\right)\,H_{6} +
   \frac{16}{3}\left(23 x - 20\right)\,H_{5,0} + \frac{8}{3}\left(189 x - 209\right)\,H_{5,1} \notag \\
&{} + \frac{4}{3}\left(13 - 28 x\right)\,H_{4,0,0} + \left(228 - \frac{680 x}{3}\right)\,H_{4,2} +
   \frac{8}{3}\left(96 - 83 x\right)\,H_{4,1,0} + \frac{4}{3}\left(206 - 193 x\right)\,H_{4,1,1} \notag \\
&{} + \frac{4}{3}\left(10 - 13 x\right)\,H_{3,0,0,0} + \frac{4}{3}\left(39 x - 38\right)\,H_{3,3}
   - 4\left(x + 9\right)\,H_{3,2,0} + \frac{4}{3}\left(248 x - 221\right)\,H_{3,2,1} \notag \\
&{} + \left(\frac{608}{3} - 140 x\right)\,H_{3,1,0,0} - \frac{8}{3}\left(x + 13\right)\,H_{3,1,2}
   + \frac{8}{3}\left(59 - 61 x\right)\,H_{3,1,1,0} + 12\left(x - 2\right)\,H_{3,1,1,1} \notag \\
&{} - 36 \bx\,H_{2,0,0,0,0} + \left(40 x - \frac{76}{3}\right)\,H_{2,4} - \frac{4}{3}\left(3 x +
   8\right)\,H_{2,3,0} + \frac{172}{3}\left(x - 2\right)\,H_{2,3,1} + \frac{8}{3}\left(14 - 19
   x\right)\,H_{2,2,0,0} \notag \\
&{} + \frac{28}{3}\left(6 - x\right)\,H_{2,2,2} + \left(40 - \frac{92 x}{3}\right)\,H_{2,2,1,0} +
   \frac{4}{3}\left(91 - 120 x\right)\,H_{2,2,1,1} + \frac{4}{3}\left(35 - 26
   x\right)\,H_{2,1,0,0,0} \notag \\
&{} + 24\left(x - 2\right)\,H_{2,1,3} + \frac{4}{3}\left(11 x - 52\right)\,H_{2,1,2,0} +
   \frac{8}{3}\left(26 - 17 x\right)\,H_{2,1,2,1} + \frac{4}{3}\left(133 - 88
   x\right)\,H_{2,1,1,0,0} \notag \\*
&{} + \frac{16}{3}\left(2 - x\right)\,H_{2,1,1,2} + \frac{20}{3}\left(22 x -
   21\right)\,H_{2,1,1,1,0},
 \label{eq:supp-hard-2FA}\\[5pt]
\mathbb{R}_{\ct{F2A}}(x)={}& - \frac{33157}{540} - \frac{7393 \zeta_2}{45} +
   \frac{\zeta_3}{45}\left(3611 + \frac{813}{x \bx}\right) - \zeta_4\left(\frac{9989 x \bx}{30} -
   \frac{6659}{45} - \frac{328}{15 x \bx} + \frac{88}{5 x^{2} \bx^{2}}\right) \notag \\*
&{} - \frac{\zeta_2 \zeta_3}{30}\left(3678 x \bx - 3381 - \frac{242}{x \bx} + \frac{38}{x^{2}
   \bx^{2}}\right) + \frac{2 \zeta_5}{15}\left(2400 x \bx - 2984 + \frac{605}{x \bx} -
   \frac{95}{x^{2} \bx^{2}}\right) - \frac{307 \zeta_3^{2}}{6} + \frac{2201 \zeta_6}{144} \notag \\
&{} - \left[\frac{248711 x}{405} + \frac{53339}{810} + \frac{\zeta_2}{135}\left(7074 x^{2} + 4309
   x - 4585 + \frac{792}{\bx}\right)\right. \notag \\*
&\quad \left.{}+ \zeta_3\left(\frac{504 x^{2}}{5} + 170 x - \frac{689}{5} - \frac{35}{3 \bx} -
   \frac{88}{5 \bx^{2}} + \frac{76}{5 x}\right) - \frac{\zeta_4}{5}\left(282 x^{2} - 860 x +
   339\right) + \frac{4 \zeta_2 \zeta_3}{3}\left(22 - 43 x\right)\right. \notag \\*
&\quad \left.{}+ \zeta_5\left(96 - 196 x\right)\right]\,\ln x \notag \\
&{} + \left[\frac{4979 x}{30} + \frac{31}{2} + \frac{44}{15 \bx} - \frac{\zeta_2}{30}\left(491
   x^{2} - 191 x + 292 + \frac{60}{\bx} + \frac{88}{\bx^{2}}\right) + \frac{\zeta_3}{15}\left(159
   x^{2} + 473 x - 660\right)\right. \notag \\*
&\quad \left.{}+ \zeta_4\left(22 - 36 x\right)\right]\,\ln^{2} x \notag \\
&{} + \left[\frac{12362 x}{135} + \frac{3821}{45} - \frac{2 \zeta_2}{45}\left(1128 x - 802 -
   \frac{57}{\bx} - \frac{57}{x}\right) + \frac{\zeta_3}{15}\left(555 x^{2} - 2052 x + 3666 -
   \frac{830}{\bx} + \frac{190}{\bx^{2}}\right)\right. \notag \\*
&\quad \left.{}- \frac{\zeta_4}{6}\left(157 x + 60\right)\right]\,H_{2} \notag \\
&{} - \frac{1}{90}\left(2 x \zeta_2 - 240 x \zeta_3 + 1251 x - 168 \zeta_2 + 112\right)\,\ln^{3} x \notag \\
&{} + \left[\frac{262 x^{2}}{5} + \frac{5437 x}{135} - \frac{1259}{27} + \frac{38}{15 \bx} +
   \frac{2 \zeta_2}{15}\left(300 x^{2} - 42 x + 39 - \frac{83}{\bx} + \frac{19}{\bx^{2}}\right) +
   \frac{2 \zeta_3}{3}\left(116 - 31 x\right)\right]\,H_{3} \notag \\
&{} - \left[\frac{262 x^{2}}{5} + \frac{3517 x}{135} - \frac{890}{27} + \frac{88}{15 \bx} +
   \frac{2 \zeta_2}{15}\left(420 x^{2} - 125 x - 11\right) - \frac{4 \zeta_3}{3}\left(31 x +
   2\right)\right]\,H_{2,0} \notag \\
&{} + \frac{1}{15}\left(561 x^{2} \zeta_2 - 202 x \zeta_2 + 1360 x \zeta_3 + 1769 x - 158 \zeta_2
   - 160 \zeta_3 + 298 - \frac{88}{x}\right)\,H_{2,1} \notag \\
&{} - \frac{1}{45}\left(39 x^{2} + 2340 x \zeta_2 + 2017 x - 2640 \zeta_2 - 2980\right)\,H_{4} \notag \\
&{} + \left[\frac{168 x^{2}}{5} - \frac{179 x}{45} - \frac{346}{45} - \frac{4}{\bx} - \frac{88}{15
   \bx^{2}} - 4 \zeta_2\left(x + 1\right)\right]\,H_{3,0} \notag \\
&{} - \left(\frac{272 x^{2}}{5} + \frac{65 x \bx}{3} - \frac{556 x}{9} + \frac{119}{45} +
   \frac{1}{3 \bx} - \frac{80 \bx \zeta_2}{3}\right)\,H_{3,1} \notag \\
&{} - \left[\frac{491 x^{2}}{15} - \frac{340 x}{9} + \frac{3074}{45} - \frac{4}{\bx} -
   \frac{88}{15 \bx^{2}} + \zeta_2\left(4 x - \frac{8}{3}\right)\right]\,H_{2,0,0} \notag \\
&{} - \left[88 x^{2} + \frac{272 x \bx}{5} - \frac{5924 x}{45} + \frac{1294}{45} + \frac{38}{15
   \bx} + \zeta_2\left(\frac{32 x}{3} - 16\right)\right]\,H_{2,2} \notag \\
&{} + \left[\frac{199 x^{2}}{3} - \frac{3557 x}{45} + \frac{613}{45} + \frac{1}{3 \bx} +
   \frac{38}{15 x} + \frac{2 \zeta_2}{3}\left(8 - 31 x\right)\right]\,H_{2,1,0} +
   \frac{4}{3}\left(25 x + 8 \bx \zeta_2\right)\,H_{2,1,1} \notag \\
&{} + \frac{2}{15}\left(221 x - 392\right)\,H_{5} + \frac{1}{15}\left(561 x^{2} - 620 x +
   98\right)\,H_{4,0} + \left(96 x^{2} - 72 x + \frac{196}{15}\right)\,H_{4,1} \notag \\
&{} - \frac{1}{15}\left(561 x^{2} - 430 x - 364\right)\,H_{3,0,0} - \frac{2}{15}\left(360 x^{2} -
   140 x + 146 - \frac{83}{\bx} + \frac{19}{\bx^{2}}\right)\,H_{3,2} \notag \\
&{} - \frac{2}{15}\left(480 x^{2} - 454 x - 87\right)\,H_{3,1,0} - \frac{4}{15}\left(32 x +
   7\right)\,H_{3,1,1} + \frac{4}{15}\left(91 - 61 x\right)\,H_{2,0,0,0} \notag \\
&{} + \frac{2}{15}\left(480 x^{2} - 179 x + 16 - \frac{83}{\bx} +
   \frac{19}{\bx^{2}}\right)\,H_{2,3} + \frac{4}{15}\left(180 x^{2} - 261 x +
   133\right)\,H_{2,2,0} \notag \\
&{} + \frac{1}{15}\left(561 x^{2} + 146 x - 670\right)\,H_{2,2,1} - \left(96 x^{2} - \frac{266
   x}{3} + 44\right)\,H_{2,1,0,0} - \frac{1}{5}\left(187 x^{2} - 102 x - 76\right)\,H_{2,1,2} \notag \\
&{} + \frac{2}{15}\left(205 - 148 x\right)\,H_{2,1,1,0} + \frac{136 \bx}{3}\,H_{5,0} +
   \frac{8}{3}\left(43 - 38 x\right)\,H_{5,1} - \frac{56 \bx}{3}\,\left(H_{4,0,0} +
   H_{2,1,0,0,0}\right) \notag \\
&{} + \frac{2}{3}\left(57 x - 68\right)\,H_{4,2} + \left(64 x - \frac{208}{3}\right)\,H_{4,1,0} +
   \frac{4}{3}\left(37 x - 40\right)\,H_{4,1,1} - 32 \bx\,H_{3,0,0,0} + \frac{4}{3}\left(11 - 9
   x\right)\,H_{3,3} \notag \\
&{} + \left(\frac{52}{3} - 6 x\right)\,H_{3,2,0} + \frac{4}{3}\left(47 - 52 x\right)\,H_{3,2,1} +
   \frac{4}{3}\left(31 x - 42\right)\,H_{3,1,0,0} + \left(\frac{38 x}{3} - 8\right)\,H_{3,1,2} \notag \\
&{} + \left(26 x - 20\right)\,H_{3,1,1,0} + \frac{2}{3}\left(6 - 5 x\right)\,H_{2,4} + \left(12 -
   \frac{34 x}{3}\right)\,H_{2,3,0} + \frac{4}{3}\left(13 - x\right)\,H_{2,3,1} +
   \frac{4}{3}\left(x - 2\right)\,H_{2,2,0,0} \notag \\
&{} + \frac{2}{3}\left(x - 10\right)\,H_{2,2,2} + \left(\frac{4 x}{3} - 14\right)\,H_{2,2,1,0} +
   \frac{2}{3}\left(49 x - 40\right)\,H_{2,2,1,1} + \frac{2}{3}\left(13 x + 2\right)\,H_{2,1,3} +
   \frac{34}{3}\,H_{2,1,2,0} \notag \\*
&{} + \frac{8}{3}\left(7 x - 6\right)\,H_{2,1,2,1} + \left(10 x -
   \frac{76}{3}\right)\,H_{2,1,1,0,0} + \left(4 x - \frac{8}{3}\right)\,H_{2,1,1,2} +
   \frac{4}{3}\left(26 - 31 x\right)\,H_{2,1,1,1,0},
 \label{eq:supp-hard-F2A}\\[5pt]
\mathbb{R}_{\ct{2F}\beta_0}(x)={}& \frac{10193}{240} + \frac{3991 \zeta_2}{60} -
   \frac{\zeta_3}{30}\left(3301 + \frac{798}{x \bx}\right) + \zeta_4\left(\frac{936 x \bx}{5} +
   \frac{11299}{120} - \frac{2511}{20 x \bx} + \frac{222}{5 x^{2} \bx^{2}}\right) \notag \\*
&{} - \frac{\zeta_2 \zeta_3}{15}\left(54 x \bx + 112 - \frac{36}{x \bx} + \frac{9}{x^{2}
   \bx^{2}}\right) + \zeta_5\left(\frac{1054}{5} + \frac{24}{x \bx} - \frac{6}{x^{2}
   \bx^{2}}\right) \notag \\
&{} + \left[\frac{391249 x}{1080} - \frac{877}{180} + \frac{\zeta_2}{45}\left(7722 x^{2} - 4198 x
   - 215 + \frac{666}{\bx}\right)\right. \notag \\*
&\quad \left.{}+ \frac{2 \zeta_3}{15}\left(1404 x^{2} - 2740 x + 796 + \frac{270}{\bx} -
   \frac{333}{\bx^{2}} - \frac{54}{x}\right) - \frac{\zeta_4}{5}\left(108 x^{2} - 285 x +
   281\right)\right]\,\ln x \notag \\
&{} - \left[\frac{21947 x}{360} + \frac{563}{24} + \frac{37}{5 \bx} + \frac{\zeta_2}{30}\left(936
   x^{2} - 1561 x + 242 + \frac{180}{\bx} - \frac{222}{\bx^{2}}\right) - \frac{\zeta_3}{5}\left(18
   x^{2} + 171 x - 85\right)\right]\,\ln^{2} x \notag \\
&{} + \left[\frac{11717 x}{135} - \frac{617}{135} + \frac{\zeta_2}{45}\left(2299 x + 894 +
   \frac{54}{\bx} + \frac{54}{x}\right) + \frac{2 \zeta_3}{15}\left(135 x^{2} + 649 x - 967 -
   \frac{90}{\bx} + \frac{45}{\bx^{2}}\right)\right]\,H_{2} \notag \\
&{} - \frac{1}{90}\left(162 x \zeta_2 - 859 x + 72 \zeta_2 - 128\right)\,\ln^{3} x \notag \\
&{} - \left[\frac{858 x^{2}}{5} + \frac{6838 x}{135} - \frac{1441}{27} - \frac{6}{5 \bx} + \frac{2
   \zeta_2}{15}\left(37 x + 21 + \frac{18}{\bx} - \frac{9}{\bx^{2}}\right)\right]\,H_{3} \notag \\
&{} + \frac{1}{45}\left(7722 x^{2} - 210 x \zeta_2 - 784 x + 1146 \zeta_2 - 645 +
   \frac{666}{\bx}\right)\,H_{2,0} \notag \\
&{} - \frac{2}{135}\left(243 x^{2} \zeta_2 - 81 x \zeta_2 - 3508 x - 3249 \zeta_2 - 771 -
   \frac{999}{x}\right)\,H_{2,1} + \frac{1}{3}\left(5 - 7 x\right)\,\ln^{4} x \notag \\
&{} + \frac{1}{45}\left(5616 x^{2} + 683 x - 3305\right)\,H_{4} - \frac{2}{45}\left(1404 x^{2} -
   568 x - 962 + \frac{270}{\bx} - \frac{333}{\bx^{2}}\right)\,H_{3,0} \notag \\
&{} - \frac{1}{45}\left(2808 x^{2} - 565 x - 826\right)\,H_{3,1} - \frac{1}{5}\left(312 x^{2} + 45
   x - 144 - \frac{60}{\bx} + \frac{74}{\bx^{2}}\right)\,H_{2,0,0} \notag \\
&{} + \frac{1}{45}\left(2160 x^{2} - 648 x \bx - 2931 x - 1564 - \frac{54}{\bx}\right)\,H_{2,2} +
   \frac{1}{45}\left(1923 x + 1268 + \frac{54}{x}\right)\,H_{2,1,0} \notag \\
&{} + 2\left(5 - 7 x\right)\,H_{2,1,1} - \frac{\bx}{3}\,\ln^{5} x + \frac{2}{15}\left(728 - 579
   x\right)\,H_{5} - \frac{2}{15}\left(27 x^{2} - 100 x + 151\right)\,H_{4,0} \notag \\
&{} - \frac{4}{15}\left(20 x + 91\right)\,H_{4,1} + \frac{2}{15}\left(27 x^{2} + 155 x -
   338\right)\,H_{3,0,0} + \frac{2}{15}\left(80 x + 199 + \frac{18}{\bx} -
   \frac{9}{\bx^{2}}\right)\,H_{3,2} \notag \\
&{} + \frac{4}{15}\left(67 x - 119\right)\,H_{3,1,0} + \frac{4}{15}\left(73 x +
   13\right)\,H_{3,1,1} - \frac{376 \bx}{15}\,H_{2,0,0,0} + \frac{2}{15}\left(116 x - 4 -
   \frac{18}{\bx} + \frac{9}{\bx^{2}}\right)\,H_{2,3} \notag \\
&{} + \frac{2}{15}\left(261 - 92 x\right)\,H_{2,2,0} - \frac{2}{15}\left(27 x^{2} + 122
   x\right)\,H_{2,2,1} - 2\left(8 x + 5\right)\,H_{2,1,0,0} \notag \\*
&{} + \frac{2}{15}\left(27 x^{2} + 58 x - 286\right)\,H_{2,1,2} + \left(36 - \frac{46
   x}{15}\right)\,H_{2,1,1,0} - \frac{44 x}{3}\,H_{2,1,1,1},
 \label{eq:supp-hard-2Fbeta0}\\[5pt]
\mathbb{R}_{\ct{F}\beta_1}(x)={}& - \frac{1061}{90} - \frac{313 \zeta_2}{90} +
   \frac{\zeta_3}{90}\left(1541 + \frac{198}{x \bx}\right) - \frac{\zeta_4}{180}\left(2592 x \bx +
   1367 - \frac{2493}{x \bx} + \frac{864}{x^{2} \bx^{2}}\right) \notag \\*
&{} + \frac{\zeta_2 \zeta_3}{5}\left(6 x \bx + 3 - \frac{4}{x \bx} + \frac{1}{x^{2}
   \bx^{2}}\right) - \zeta_5\left(\frac{169}{15} + \frac{8}{x \bx} - \frac{2}{x^{2}
   \bx^{2}}\right) \notag \\
&{} - \left[\frac{2039}{270} - \frac{2053 x}{270} + \frac{\zeta_2}{135}\left(1782 x^{2} - 643 x -
   530 + \frac{216}{\bx}\right)\right. \notag \\*
&\quad \left.{}+ \frac{\zeta_3}{45}\left(648 x^{2} - 875 x + 32 + \frac{180}{\bx} -
   \frac{216}{\bx^{2}} - \frac{108}{x}\right) - \frac{\zeta_4}{5}\left(36 x^{2} - 45 x +
   17\right)\right]\,\ln x \notag \\
&{} - \left[\frac{179 x}{90} - \frac{49}{18} - \frac{4}{5 \bx} - \frac{\zeta_2}{30}\left(72 x^{2}
   - 67 x - 36 + \frac{20}{\bx} - \frac{24}{\bx^{2}}\right) + \frac{2 \zeta_3}{5}\left(3 x^{2} +
   x\right)\right]\,\ln^{2} x \notag \\
&{} - \left[\frac{1829 x}{135} - \frac{41}{15} + \frac{2 \zeta_2}{45}\left(54 x + 19 +
   \frac{9}{\bx} + \frac{9}{x}\right) + \frac{2 \zeta_3}{15}\left(45 x^{2} + 13 x - 74 -
   \frac{30}{\bx} + \frac{15}{\bx^{2}}\right)\right]\,H_{2} \notag \\
&{} - \frac{1}{90}\left(6 x \zeta_2 - 17 x - 24 \zeta_2 + 46\right)\,\ln^{3} x + \left[\frac{66
   x^{2}}{5} + \frac{251 x}{135} - \frac{106}{27} - \frac{2}{5 \bx} - \frac{2 \zeta_2}{15}\left(x
   - 2 - \frac{6}{\bx} + \frac{3}{\bx^{2}}\right)\right]\,H_{3} \notag \\
&{} - \frac{1}{135}\left(1782 x^{2} - 90 x \zeta_2 - 274 x + 306 \zeta_2 - 215 +
   \frac{216}{\bx}\right)\,H_{2,0} \notag \\
&{} + \frac{2}{15}\left(9 x^{2} \zeta_2 - 3 x \zeta_2 - 29 x - 27 \zeta_2 + 2 -
   \frac{12}{x}\right)\,H_{2,1} - \frac{4}{45}\left(108 x^{2} - 16 x - 65\right)\,H_{4} \notag \\
&{} + \frac{1}{45}\left(216 x^{2} - 187 x - 98 + \frac{60}{\bx} -
   \frac{72}{\bx^{2}}\right)\,H_{3,0} + \frac{1}{45}\left(216 x^{2} - 65 x - 82\right)\,H_{3,1} \notag \\
&{} + \frac{1}{45}\left(216 x^{2} + 175 x - 202 - \frac{60}{\bx} +
   \frac{72}{\bx^{2}}\right)\,H_{2,0,0} + \frac{1}{45}\left(216 x \bx + 37 x + 118 +
   \frac{18}{\bx}\right)\,H_{2,2} \notag \\
&{} - \frac{2}{45}\left(68 x + 38 + \frac{9}{x}\right)\,H_{2,1,0} + \frac{4}{15}\left(19 x -
   28\right)\,H_{5} + \frac{2}{15}\left(9 x^{2} - 10 x + 7\right)\,H_{4,0} + \frac{2}{15}\left(5 x
   + 14\right)\,H_{4,1} \notag \\
&{} - \frac{2}{15}\left(9 x^{2} + 5 x - 26\right)\,H_{3,0,0} - \frac{2}{15}\left(5 x + 13 +
   \frac{6}{\bx} - \frac{3}{\bx^{2}}\right)\,H_{3,2} + \frac{2}{15}\left(21 - 13
   x\right)\,H_{3,1,0} \notag \\
&{} - \frac{2}{15}\left(7 x + 2\right)\,H_{3,1,1} + \frac{52 \bx}{15}\,H_{2,0,0,0} -
   \frac{2}{15}\left(7 x + 2 - \frac{6}{\bx} + \frac{3}{\bx^{2}}\right)\,H_{2,3} +
   \frac{2}{15}\left(4 x - 17\right)\,H_{2,2,0} \notag \\*
&{} + \frac{2}{15}\left(9 x^{2} + 4 x\right)\,H_{2,2,1} + 2 x\,H_{2,1,0,0} - \frac{2}{15}\left(9
   x^{2} - 4 x - 22\right)\,H_{2,1,2} + \frac{2}{15}\left(x - 20\right)\,H_{2,1,1,0},
 \label{eq:supp-hard-Fbeta1}\\[5pt]
\mathbb{R}_{\ct{F2}\beta_0}(x)={}& - \frac{9517}{432} - \zeta_3 + \frac{1}{162}\left(275 x - 216
   \bx \zeta_3 + 562\right)\,\ln x + \frac{1}{18}\left(32 - 71 x\right)\,\ln^{2} x +
   \left(\frac{29}{9} - 26 x\right)\,H_{2} \notag \\*
&{} + \frac{1}{9}\left(13 x - 10\right)\,\ln^{3} x + \frac{4}{9}\left(29 x - 3\right)\,H_{3} +
   \left(2 - \frac{44 x}{3}\right)\,H_{2,1} + \frac{\bx}{6}\,\ln^{4} x - \frac{10 x}{3}\,H_{4} \notag \\*
&{} + 4 x\,\left(H_{3,1} - H_{2,1,1}\right),
 \label{eq:supp-hard-F2beta0}\\[5pt]
\mathbb{R}_{\gamma\ct{S}}(x)={}&32\,\bigg\{
  1+3\zeta_2+\frac{23}{3}\zeta_3
  +\left(\frac{21}{4}-\frac{21}{2}x\bx\right)\zeta_4
  -\frac{20}{3}\zeta_5+\frac{41}{3}\zeta_6
  -10x\bx\,\zeta_2\zeta_3+8\zeta_3^2\notag\\*
&\qquad{}+x\left[21+(11-3x)\zeta_2+28\zeta_3+20\bx\zeta_4
                   -4\zeta_2\zeta_3-40\zeta_5\right]H_0
   -x\left[13-(4-3x)\zeta_2+8\bx\zeta_3\right]H_{0,0}\notag\\*
&\qquad{}-\left[5-4x-(1-6x)\zeta_2+26x\bx\zeta_3\right]H_2
  -x\left(11-3x+4\bx\zeta_2+20\zeta_3\right)H_3\notag\\*
&\qquad{}-(2-4x+3x^2)H_{2,0}
  -\left(4+3x-2x\bx\zeta_2+20x\zeta_3\right)H_{2,1}
  -x(4-3x)\left(H_4-H_{2,0,0}\right)\notag\\*
&\qquad{}-x(4+3x-4\zeta_2)H_{3,1}
  +(6x-1)H_{2,2}+(1-2x+3x^2)H_{2,1,0}+4x\zeta_2 H_{2,1,1}\notag\\*
&\qquad{}+2x\bx\left(H_{4,0}-2H_{4,1}-H_{3,0,0}+2H_{3,2}
                     -2H_{2,2,0}+H_{2,2,1}+2H_{2,1,0,0}-H_{2,1,2}\right)\notag\\*
&\qquad{}+4x\left(H_{3,2,1}-H_{3,1,2}+H_{2,1,2,1}-H_{2,1,1,2}\right)\bigg\}\,.
 \label{eq:supp-fl11-one-sided}
\end{align}
\endgroup

\Needspace{9\baselineskip}
The logarithmic terms in Eq.~\eqref{eq:supp-colors} can be determined
from the scale independence of the factorization formula~\eqref{eq:fact},
employing the ERBL evolution kernel through three loops~\cite{Efremov:1979qk,Lepage:1979zb,Lepage:1980fj,Dittes:1983dy,Sarmadi:1982yg,Katz:1984gf,Mikhailov:1984ii,Mueller:1993hg,Belitsky:1999gu,Braun:2014vba,Braun:2017cih,Chen:2026kvj}
and the one-loop~\cite{delAguila:1981nk,Braaten:1982yp,Kadantseva:1985kb}
and two-loop~\cite{Gao:2021iqq,Braun:2021grd} hard CFs.
The coefficients of $L$ are
\begingroup
\setlength{\jot}{2pt}
\allowdisplaybreaks[4]
\begin{align}
\bbGamma_{\ct{3F},1}(x)&= - \frac{1001}{16} + 126 \zeta_5 + \frac{351 \zeta_3}{2}
   + \frac{157 \zeta_4}{4} - \frac{425 \zeta_2}{2} - 66 \zeta_2 \zeta_3 - 168 x \bx \zeta_4 \notag \\*
&\quad{} - \left[70 \zeta_2 - 150 \zeta_3 - 11 \zeta_4 + \frac{1}{4}\left(331
   - 192 x \zeta_2 + 488 x \zeta_3 + 44 x \zeta_4 + 2077 x\right)\right]\,\ln x \notag \\
&\quad{} + \left[\frac{x}{2} - \zeta_2 \left(24 x^{2} - 10 x + 6\right)
   - \zeta_3 \left(52 - 64 x\right) + \frac{51}{2}\right]\,\ln^{2} x \notag \\
&\quad{} - 4 \left(35 x \zeta_2 - 4 x \zeta_3 - 65 x - 8 \zeta_2 + 24 \zeta_3 - 3\right)\,H_{2}
   - \frac{1}{3}\left(8 x \zeta_2 + 11 x - 54\right)\,\ln^{3} x \notag \\
&\quad{} + \left[12 x \left(9 \zeta_2 + 2\right) - 76 \zeta_2 - 50\right]\,H_{3}
   - \left[22 x + 2 \zeta_2 \left(40 x - 16\right) - 70\right]\,H_{2,0} \notag \\
&\quad{} - \left[6 x \left(6 \zeta_2 - 23\right) - 20 \zeta_2 + 24\right]\,H_{2,1}
   - \frac{3}{2}\,\ln^{4} x + \left(48 x^{2} - 68 x + 72\right)\,H_{4}
   + \left(8 x - 24\right)\,H_{3,0} \notag \\
&\quad{} - \left(48 x^{2} + 42 x + 12\right)\,H_{3,1} - \left(48 x^{2} - 8 x + 36\right)\,H_{2,0,0}
   + 94 x\,H_{2,2} + \left(48 x^{2} - 72 x - 16\right)\,H_{2,1,0} \notag \\
&\quad{} + \left(46 x + 12\right)\,H_{2,1,1} - \bx\,\ln^{5} x - \left(112 x - 144\right)\,H_{5}
   + \left(40 x - 48\right)\,H_{4,0} + \left(276 x - 240\right)\,H_{4,1} \notag \\
&\quad{} + \left(24 x - 32\right)\,H_{3,0,0} - \left(132 x - 120\right)\,H_{3,2}
   - \left(60 x - 84\right)\,H_{3,1,0} - \left(56 x - 48\right)\,H_{3,1,1} - 40 \bx\,H_{2,0,0,0} \notag \\
&\quad{} - \left(28 x - 40\right)\,H_{2,3} - \left(32 x - 8\right)\,H_{2,2,0}
   + \left(120 x - 104\right)\,H_{2,2,1} + \left(12 x + 12\right)\,H_{2,1,0,0} \notag \\*
&\quad{} - 24\,H_{2,1,2} - \left(84 x - 68\right)\,H_{2,1,1,0} - 12 x\,H_{2,1,1,1},\notag\\[4pt]
\bbGamma_{\ct{2FA},1}(x)&= \frac{130}{3} + \frac{7676 \zeta_2}{45} - \frac{1354 \zeta_3}{15} +
   \zeta_4\left(84 x \bx - \frac{401}{4}\right) + 78 \zeta_2 \zeta_3 - 162 \zeta_5 \notag \\*
&{} + \left[\frac{6884 x}{15} + \frac{3158}{45} - \frac{4 \zeta_2}{5}\left(66 x^{2} - 7 x -
   10\right) + \frac{14 \zeta_3}{5}\left(78 x - 85\right) - \bx \zeta_4\right]\,\ln x \notag \\
&{} + \left[\frac{359}{45} - \frac{3446 x}{45} + \frac{\zeta_2}{5}\left(60 x^{2} + 17 x -
   14\right) + 2 \zeta_3\left(5 x - 8\right)\right]\,\ln^{2} x \notag \\
&{} + \frac{2}{45}\left(819 x \zeta_2 - 1440 x \zeta_3 - 6398 x - 1080 \zeta_2 + 2340 \zeta_3 -
   606\right)\,H_{2} - \frac{4}{3}\left(5 x \zeta_2 + 4 \bx - 6 \zeta_2\right)\,\ln^{3} x \notag \\
&{} + \left[\frac{264 x^{2}}{5} - \frac{464 x}{15} + 20 + \zeta_2\left(60 - 68
   x\right)\right]\,H_{3} - \frac{2}{15}\left(396 x^{2} - 360 x \zeta_2 + 8 x + 180 \zeta_2 +
   235\right)\,H_{2,0} \notag \\
&{} + \left[20 - \frac{332 x}{3} + 4 \zeta_2\left(4 x - 5\right)\right]\,H_{2,1} - \left(24 x^{2}
   + \frac{126 x}{5} - 8\right)\,H_{4} + \frac{6}{5}\left(2 x - 11\right)\,H_{3,0} \notag \\
&{} + \frac{6}{5}\left(20 x^{2} + 5 x - 4\right)\,H_{3,1} + \frac{8}{5}\left(15 x^{2} + 13 x +
   7\right)\,H_{2,0,0} + \frac{2}{5}\left(109 - 103 x\right)\,H_{2,2} \notag \\
&{} - \frac{2}{5}\left(60 x^{2} - 83 x + 82\right)\,H_{2,1,0} + 8\left(8 x - 9\right)\,H_{5} +
   \left(48 - 44 x\right)\,H_{4,0} + 4\left(46 - 47 x\right)\,H_{4,1} + 4\,H_{3,0,0} \notag \\
&{} + \left(88 x - 76\right)\,H_{3,2} + 12\left(6 x - 7\right)\,H_{3,1,0} + 8\left(2 x -
   3\right)\,H_{3,1,1} + 32 \bx\,H_{2,0,0,0} - 4 \bx\,H_{2,3} + 12 x\,H_{2,2,0} \notag \\*
&{} + 4\left(21 - 29 x\right)\,H_{2,2,1} - 12\,H_{2,1,0,0} + 4\left(2 x + 3\right)\,H_{2,1,2} +
   \left(92 x - 76\right)\,H_{2,1,1,0},\notag\\[4pt]
\bbGamma_{\ct{F2A},1}(x)&= - \frac{51}{4} - \frac{272 \zeta_2}{5} + \frac{444 \zeta_3}{5} - 10
   \zeta_4 - 7 \zeta_2 \zeta_3 - 5 \zeta_5 \notag \\*
&{} - \frac{1}{15}\left(504 x^{2} \zeta_2 + 452 x \zeta_2 + 1068 x \zeta_3 + 1207 x + 660 \bx
   \zeta_4 - 440 \zeta_2 - 1320 \zeta_3 + 553\right)\,\ln x \notag \\
&{} + \frac{4}{15}\left(3 x \zeta_2 + 79 x - 21 \zeta_2 + 14\right)\,\ln^{2} x -
   \frac{2}{15}\left(84 x \zeta_2 - 135 x \zeta_3 - 328 x - 90 \zeta_2 + 180 \zeta_3 -
   216\right)\,H_{2} \notag \\
&{} + \frac{4}{15}\left(126 x^{2} + 113 x - 30 \bx \zeta_2 - 110\right)\,H_{3} -
   \frac{8}{15}\left(63 x^{2} + 19 x - 15 \bx \zeta_2 - 55\right)\,H_{2,0} + 2\left(x \zeta_2 + 10
   x\right)\,H_{2,1} \notag \\
&{} + \left(28 - \frac{92 x}{5}\right)\,H_{4} + \frac{6}{5}\left(4 x - 7\right)\,H_{3,0} -
   \frac{28}{5}\,H_{3,1} + \frac{2}{5}\left(34 x - 49\right)\,H_{2,0,0} + \frac{4}{5}\left(7 x -
   1\right)\,H_{2,2} \notag \\
&{} + \frac{4}{5}\left(8 - 7 x\right)\,H_{2,1,0} - 16 \bx\,\left(H_{4,0} - H_{3,0,0}\right) - 32
   \bx\,H_{4,1} + 8 \bx\,\left(H_{3,2} - H_{2,3} + H_{2,1,0,0}\right) \notag \\*
&{} + 24 \bx\,H_{3,1,0} + 2\left(11 x - 8\right)\,H_{2,2,1} - 2 x\,H_{2,1,2} + 4\left(4 - 5
   x\right)\,H_{2,1,1,0},\notag\\[4pt]
\bbGamma_{\ct{2F}\beta_0,1}(x)&= \frac{943}{16} + \frac{1859 \zeta_2}{90} - \frac{773 \zeta_3}{15}
   + \frac{179 \zeta_4}{4} + \left[\frac{9931 x}{180} + \frac{1361}{20} + \frac{2
   \zeta_2}{15}\left(468 x^{2} - 271 x + 100\right) + \zeta_3\left(34 - \frac{326
   x}{5}\right)\right]\,\ln x \notag \\*
&{} + \frac{1}{90}\left(432 x \zeta_2 - 389 x + 36 \zeta_2 - 1879\right)\,\ln^{2} x +
   \frac{2}{45}\left(603 x \zeta_2 + 1889 x + 45 \zeta_2 - 447\right)\,H_{2} \notag \\
&{} + \frac{1}{3}\left(25 x - 17\right)\,\ln^{3} x - \frac{1}{15}\left(936 x^{2} + 743 x -
   490\right)\,H_{3} + \frac{4}{15}\left(234 x^{2} + 62 x - 125\right)\,H_{2,0} \notag \\
&{} + \left(\frac{2 x}{3} + 8\right)\,H_{2,1} + \frac{5 \bx}{3}\,\ln^{4} x + \left(\frac{278 x}{5}
   - 52\right)\,H_{4} + \frac{2}{5}\left(59 - 33 x\right)\,H_{3,0} + \left(2 x +
   \frac{52}{5}\right)\,H_{3,1} \notag \\*
&{} + \frac{122 \bx}{5}\,H_{2,0,0} - \frac{52}{5}\left(x + 2\right)\,H_{2,2} + \frac{2}{5}\left(21
   x + 31\right)\,H_{2,1,0} - 12 x\,H_{2,1,1},\notag\\[4pt]
\bbGamma_{\ct{F}\beta_1,1}(x)&= - \frac{35}{6} - \frac{6 \zeta_2}{5} + \frac{32 \zeta_3}{5} - 2
   \zeta_4 - \frac{1}{45}\left(216 x^{2} \zeta_2 + 48 x \zeta_2 - 108 x \zeta_3 - 452 x - 120
   \zeta_2 + 317\right)\,\ln x \notag \\*
&{} + \frac{1}{15}\left(6 x \zeta_2 - 17 x - 12 \zeta_2 + 23\right)\,\ln^{2} x -
   \frac{2}{15}\left(12 x \zeta_2 + 41 x - 18\right)\,H_{2} + \frac{8}{15}\left(9 x^{2} + 2 x -
   5\right)\,\left(H_{3} - H_{2,0}\right) \notag \\*
&{} + \frac{4}{5}\left(5 - 4 x\right)\,H_{4} + \frac{2}{5}\left(x - 3\right)\,H_{3,0} -
   \frac{4}{5}\,H_{3,1} - \frac{14 \bx}{5}\,H_{2,0,0} + \frac{4}{5}\left(x + 2\right)\,H_{2,2} -
   \frac{4}{5}\left(x + 1\right)\,H_{2,1,0},\notag\\[4pt]
\bbGamma_{\ct{F2}\beta_0,1}(x)&= - \frac{203}{12} + \frac{1}{9}\left(71 x - 32\right)\,\ln x +
   \frac{1}{3}\left(10 - 13 x\right)\,\ln^{2} x + \left(2 - \frac{44 x}{3}\right)\,H_{2} - \frac{2
   \bx}{3}\,\ln^{3} x + 4 x\,\left(H_{3} - H_{2,1}\right).
 \label{eq:supp-scale-1}
\end{align}
\endgroup

\Needspace{11\baselineskip}
The coefficients of $L^2$ are
\begingroup
\setlength{\jot}{3pt}
\allowdisplaybreaks[4]
\begin{align}
\bbGamma_{\ct{3F},2}(x)&= - 18 + 41 \zeta_3 + 18 \zeta_4 - 11 \zeta_2
   - \left[\frac{19 x}{2} + \zeta_2 \left(12 - 16 x\right) + \zeta_3 \left(72 x - 72\right)
   + 51\right]\,\ln x - \frac{1}{2}\left(27 - 13 x\right)\,\ln^{2} x \notag \\*
&\quad{} - \left[2 x \left(16 \zeta_2 - 5\right) - 4 \zeta_2 + 6\right]\,H_{2}
   - \left(\frac{10 x}{3} - 6\right)\,\ln^{3} x + \left(22 x - 24\right)\,H_{3}
   - \left(4 x - 18\right)\,H_{2,0} \notag \\
&\quad{} + \left(16 x + 4\right)\,H_{2,1} + 2 \bx\left(\ln^{4} x + 8\,H_{3,0} + 8\,H_{2,0,0}\right)
   + \left(28 x - 32\right)\,H_{4} - \left(32 x - 16\right)\,H_{3,1} \notag \\*
&\quad{} + \left(24 x - 16\right)\,H_{2,2} - \left(4 x + 12\right)\,H_{2,1,0}
   + 4 x\,H_{2,1,1},\notag\\*[4pt]
\bbGamma_{\ct{2FA},2}(x)&= \frac{2}{5} + \frac{16 \zeta_2}{3} - \frac{84 \zeta_3}{5} - 2 \zeta_4 -
   \frac{2}{15}\left(36 x \zeta_2 - 165 x + 180 \bx \zeta_3 + 24 \zeta_2 - 31\right)\,\ln x \notag \\*
&{} - \frac{4}{3}\left(7 x + 6 \bx \zeta_2 - 4\right)\,\ln^{2} x + \frac{8}{3}\left(6 x \zeta_2 -
   4 x - 3 \zeta_2\right)\,H_{2} + \frac{8}{5}\left(3 x + 2\right)\,\left(H_{3} - H_{2,0}\right) +
   16 \bx\,H_{4} \notag \\*
&{} - 8 \bx\,\left(H_{3,0} + H_{3,1} + H_{2,0,0}\right) + 8\left(1 - 2 x\right)\,H_{2,2} + 8
   x\,H_{2,1,0},\notag\\[4pt]
\bbGamma_{\ct{F2A},2}(x)&= - \frac{7}{10} + \frac{42 \zeta_3}{5} + \frac{28}{15}\left(5 x + 3 \bx
   \zeta_2 - 2\right)\,\ln x - \frac{28 \bx}{5}\,\left(H_{3} - H_{2,0}\right),\notag\\[4pt]
\bbGamma_{\ct{2F}\beta_0,2}(x)&= \frac{411}{20} - \frac{10 \zeta_2}{3} - \frac{68 \zeta_3}{5} -
   \frac{1}{30}\left(775 x - 48 \bx \zeta_2 - 1188\right)\,\ln x + \frac{1}{6}\left(13 - 34
   x\right)\,\ln^{2} x + \left(\frac{50 x}{3} + 2\right)\,H_{2} \notag \\*
&{} - 3 \bx\,\ln^{3} x + \frac{2}{5}\left(26 - 41 x\right)\,H_{3} - \frac{52 \bx}{5}\,H_{2,0} - 2
   x\,H_{2,1},\notag\\[4pt]
\bbGamma_{\ct{F}\beta_1,2}(x)&= - \frac{17}{20} + \frac{6 \zeta_3}{5} + \frac{1}{15}\left(35 x +
   12 \bx \zeta_2 - 23\right)\,\ln x - \frac{4 \bx}{5}\,\left(H_{3} - H_{2,0}\right),\notag\\*[4pt]
\bbGamma_{\ct{F2}\beta_0,2}(x)&= - \frac{19}{4} + \frac{1}{3}\left(13 x - 10\right)\,\ln x +
   \bx\,\ln^{2} x - 2 x\,H_{2}.
 \label{eq:supp-scale-2}
\end{align}
\endgroup

\Needspace{10\baselineskip}
The nonvanishing coefficients of $L^3$ read
\begingroup
\setlength{\jot}{2pt}
\allowdisplaybreaks[4]
\begin{align}
\bbGamma_{\ct{3F},3}(x)&= \frac{1}{12}\left(28 \zeta_2 - 56 \zeta_3 - 27\right)
   + \left(\frac{17 x}{3} - 9\right)\,\ln x + \left(4 x - 6\right)\,\ln^{2} x
   - \frac{14 x}{3}\,H_{2} - \frac{4 \bx}{3}\left(\ln^{3} x + 2\,H_{2,0}\right)
   + 4 x\,H_{2,1},\notag\\*[4pt]
\bbGamma_{\ct{2F}\beta_0,3}(x)&= - \zeta_2+\frac{9}{4}-\left(4x-6\right)\ln x
   +2\bx\,\ln^{2}x+2x H_{2},\notag\\*[4pt]
\bbGamma_{\ct{F2}\beta_0,3}(x)&= - \frac{1}{2}-\frac{2\bx}{3}\,\ln x.
 \label{eq:supp-scale-3}
\end{align}
\endgroup

The above results also provide access to the axial-vector amplitude for DVCS at N$^3$LO (see~\cite{Guo:2026swz} for a recent review).
In the conventions of Ref.~\cite{Braun:2021grd},
the corresponding three-loop CF for the flavor-nonsinglet $u-d$
combination can be readily obtained from Eq.~\eqref{eq:supp-full-hard}
by setting $x=(\xi-y)/(2\xi)$, where $y$ and $\xi$ denote the average
quark momentum fraction and the skewness parameter, respectively.
The continuation to the DGLAP region $|y|>\xi$ is performed with
the prescription $\xi\to\xi-i0$.

\clearpage
\twocolumngrid

\bibliographystyle{apsrev4-1}
\linespread{0.98}\selectfont
\interlinepenalty=10000
\bibliography{references}

\end{document}